\documentclass[aps,pra,reprint,superscriptaddress,nofootinbib,longbibliography,floatfix]{revtex4-2}
\usepackage[T1]{fontenc}
\usepackage{lmodern}
\usepackage{amsmath,amssymb,bm,booktabs,array,graphicx,xcolor,hyperref,microtype}
\hypersetup{colorlinks=true,linkcolor=blue,citecolor=blue,urlcolor=blue}
\newcommand{\muN}{\mu_{\mathrm N}}
\newcommand{\kunit}{\mathrm{kHz}/(\muN\,\mathrm b)}
\begin{document}
\title{Magnetic-octupole hyperfine structure along isoelectronic sequences: prospects for quantum logic spectroscopy}
\author{Ruben de Groote}
\affiliation{Department of Physics and Astronomy, KU Leuven, B-3001 Leuven, Belgium}
\author{Deviprasath Palani}
\affiliation{National Institute of Standards and Technology, 325 Broadway, Boulder, Colorado 80305, USA}
\affiliation{University of Colorado, Denver, Colorado 80204, USA}

\date{3 December 2026}
\begin{abstract}
Nuclear magnetic-octupole moments have been measured for relatively few nuclei, in part because their extraction requires precision spectroscopy of suitable electronic states and control of higher-order hyperfine mixing. We propose extending these measurements to ions in higher charge states by combining quantum logic spectroscopy with radiofrequency or microwave interrogation of the hyperfine structure. Ions with a single $p$ electron or $p$ hole offer a common electronic structure in which a fine-structure transition provides the interface for quantum logic, and the $J=3/2$ level supports the octupole interaction. Using screened relativistic calculations across ten isoelectronic sequences, we find that the octupole electronic factor increases with charge while the magnetic-dipole--electric-quadrupole mixing contribution from the fine-structure partner decreases relative to that factor. Comparisons with correlated atomic calculations test the validity of the screened model. From the optical wavelengths and estimated radiative lifetimes, we find candidate ions in 43 elements. These results identify a common experimental strategy for extending magnetic-octupole-moment measurements to a substantially wider range of stable and radioactive nuclei.

\end{abstract}
\maketitle
\raggedbottom
\section{Introduction}

Nuclear magnetic-octupole moments probe aspects of the nuclear magnetization distribution that are not determined by magnetic-dipole moments alone. Recent nuclear density functional theory calculations of these moments illustrate their potential as tests of nuclear structure \cite{Dobaczewski2026}. Experimental coverage is nevertheless sparse compared with that of dipole and quadrupole moments \cite{BofosMertzimekis2024}. Many measured octupole moments lie on a scale of $0.1$--$1\,\muN\,\mathrm b$, comparable to the scales obtained in collective nuclear models \cite{SuekaneYamaguchi1957,Williams1962}. The difficulty is to find electronic states with sufficient octupole sensitivity and to resolve the rank-three hyperfine contribution in the presence of much larger lower-order interactions and higher-order shifts. In conventional neutral-atom beam experiments, the accessible states and interrogation times restrict the choice of systems.

Trapped ions offer high spectroscopic precision, as demonstrated by hyperfine measurements of higher nuclear moments in Ba$^+$ and Yb$^+$ \cite{Lewty2012,Lewty2013,Jiang2026}. Confinement permits repeated preparation and interrogation of the same ion. Selecting the ionic charge $q$, the number of electrons removed from the neutral atom, also provides access to different electronic configurations, hyperfine interactions and separations from other electronic states.

Many multiply charged ions lack the nearly closed optical transition required for direct laser cooling and fluorescence detection. Quantum logic spectroscopy overcomes this restriction using a second, readily laser-cooled ion. Through their shared motion, the logic ion cools the pair and reads out the spectroscopy ion's internal state \cite{Schmidt2005}. Coherent spectroscopy and optical-clock operation in Ar$^{13+}$ demonstrate the precision achievable with this approach \cite{Micke2020,King2022}. This widens the choice of charge states, provided that suitable transitions remain available for preparation, interrogation and state-dependent mapping.

Here we ask whether the electronic configurations available in multiply charged ions can make magnetic-octupole spectroscopy both more sensitive and more widely applicable. We focus on ions with one $p$ electron or one $p$ hole: their fine-structure doublets contain a $J=3/2$ state for hyperfine interrogation and a $J=1/2$ partner for optical control. We examine how the octupole interaction and second-order hyperfine mixing change along isoelectronic sequences, and whether the same doublet can serve as the optical interface for quantum logic spectroscopy. The aim is to establish the electronic conditions under which a common spectroscopy scheme can be applied across many elements.

Neutral Ga and In, and the halogens Cl, Br and I, provide experimental anchors for this study: their $p_{3/2}$ states have already been used for magnetic-octupole measurements and their hyperfine structure is well documented \cite{BofosMertzimekis2024}. The common $^2P_{1/2,3/2}$ structure permits a unified treatment of the octupole interaction and fine-structure-partner mixing, following Schwartz \cite{Schwartz1955,Schwartz1957}. In this approach, lower-order hyperfine constants constrain approximate electronic matrix elements. Modern coupled-cluster calculations for Ga and In \cite{LiTangGa2026,LiTangIn2024} allow us to test the screened estimates and the extent to which those constraints recover the octupole factor and off-diagonal matrix elements before applying the model across ionic sequences.

The paper is organised as follows. Section~\ref{sec:requirements} introduces the first-order hyperfine observables and second-order corrections. Section~\ref{sec:p_systems} develops the screened relativistic estimates and compares them with published many-body calculations, using Ga and In as benchmarks and $d$ and neutral $nsnp\,{}^3P_2$ states to test the configuration dependence of the approximations. Section~\ref{sec:charge_dependence} examines the octupole electronic factors and hyperfine mixing along ten isoelectronic sequences, including the electronic factors in Fig.~\ref{fig:allp}(a,b). Section~\ref{sec:optical} then connects this atomic analysis to a quantum logic measurement scheme and discusses the optical transitions and radiative lifetimes in Fig.~\ref{fig:allp}(c,d) that define the candidate set spanning 43 elements. The paper concludes with an element-resolved synthesis of the candidate set and discusses the prospects for extending the approach to other electronic configurations.

\section{First- and second-order hyperfine structure}
\label{sec:requirements}

The electromagnetic hyperfine Hamiltonian is written as a sum of scalar products of nuclear and electronic tensors,
\begin{equation}
 H_{\rm hfs}=\sum_{k\geq1}T_k^{(n)}\mathbin{\cdot}T_k^{(e)}.
 \label{eq:hfs_hamiltonian}
\end{equation}
The terms $k=1,2,3$ describe magnetic dipole (M1), electric quadrupole (E2) and magnetic octupole (M3) interactions. The diagonal matrix elements give the first-order hyperfine energies. Off-diagonal matrix elements mix electronic states and produce higher-order shifts, which can have the same angular dependence as the first-order octupole term.

\subsection{First-order hyperfine structure and electronic sensitivity}

The electronic angular momentum $J$ and nuclear spin $I$ combine to give hyperfine levels labelled by $F$. Their energy separations contain contributions from the nuclear magnetic-dipole, electric-quadrupole and magnetic-octupole interactions, conventionally described by the constants $A$, $B$ and $C$. A first-order magnetic-octupole interaction requires $I\geq3/2$ and $J\geq3/2$. For $J=3/2$ and $I\geq3/2$, the four hyperfine levels provide three independent intervals from which $A$, $B$ and $C$ can be determined once higher-order shifts are accounted for. The choice of electronic state must therefore consider both its angular momentum and its sensitivity to the octupole moment.

For an isolated $J=3/2$ manifold, the first-order energies (divided by Planck's constant) can be written as
\begin{equation}
\begin{aligned}
 E^{(1)}_F={}&E_{\rm el}+(-1)^{I+J+F}\\
 &\times\left[\begin{aligned}
 &\frac{AIJ}{\begin{pmatrix}I&1&I\\-I&0&I\end{pmatrix}
 \begin{pmatrix}J&1&J\\-J&0&J\end{pmatrix}}
 \begin{Bmatrix}J&I&F\\I&J&1\end{Bmatrix}\\
 &+\frac{B/4}{\begin{pmatrix}I&2&I\\-I&0&I\end{pmatrix}
 \begin{pmatrix}J&2&J\\-J&0&J\end{pmatrix}}
 \begin{Bmatrix}J&I&F\\I&J&2\end{Bmatrix}\\
 &+\frac{C}{\begin{pmatrix}I&3&I\\-I&0&I\end{pmatrix}
 \begin{pmatrix}J&3&J\\-J&0&J\end{pmatrix}}
 \begin{Bmatrix}J&I&F\\I&J&3\end{Bmatrix}\end{aligned}\right].
\end{aligned}
 \label{eq:first_order_hfs}
\end{equation}
Here $E_{\rm el}$ is the electronic energy before hyperfine splitting; parentheses and braces denote Wigner $3j$ and $6j$ symbols. The three terms have different $F$-dependences. Their angular orthogonality,
\begin{equation}
 \sum_F(2F+1)
 \begin{Bmatrix}J&I&F\\I&J&3\end{Bmatrix}
 \begin{Bmatrix}J&I&F\\I&J&k\end{Bmatrix}
 =\frac{\delta_{3k}}7,
 \label{eq:rank_orthogonality}
\end{equation}
allows the octupole contribution to be isolated:
\begin{equation}
\begin{aligned}
 C={}&7\begin{pmatrix}I&3&I\\-I&0&I\end{pmatrix}
 \begin{pmatrix}J&3&J\\-J&0&J\end{pmatrix}\\
 &\times\sum_F(2F+1)(-1)^{I+J+F}
 \begin{Bmatrix}J&I&F\\I&J&3\end{Bmatrix}E^{(1)}_F.
\end{aligned}
 \label{eq:first_order_C_extraction}
\end{equation}
This combination removes the electronic centroid and the dipole and quadrupole contributions. For example, for $I=J=3/2$, the three adjacent intervals $\Delta_{10}=E^{(1)}_1-E^{(1)}_0$, $\Delta_{21}=E^{(1)}_2-E^{(1)}_1$ and $\Delta_{32}=E^{(1)}_3-E^{(1)}_2$ give
\begin{equation}
 C=\frac{5\Delta_{10}-4\Delta_{21}+\Delta_{32}}{400}.
 \label{eq:C_from_intervals}
\end{equation}
Thus the hyperfine intervals determine $C$, from which the nuclear octupole moment $\Omega$ follows using the electronic factor $C/\Omega$.

Nuclear moments are conventionally specified for a nucleus whose spin is maximally aligned along the quantization axis, that is, in the state $M_I=I$. In the tensor convention used here, $\mu=\langle I,I|T^{(n)}_{1,0}|I,I\rangle$, $Q=2\langle I,I|T^{(n)}_{2,0}|I,I\rangle$ and $\Omega=-\langle I,I|T^{(n)}_{3,0}|I,I\rangle$ \cite{BeloyGeneral2008,BeloyBa2008}. These definitions fix the signs and numerical factors when electronic matrix elements are converted into hyperfine constants. The superscript $n$ denotes a nuclear operator.

For the representative nuclear moments discussed in the introduction, an electronic factor $|C/\Omega|=1\,\kunit$ corresponds to $|C|\sim100$--1000 Hz; a factor of $10\,\kunit$ gives $|C|\sim1$--10 kHz. The spectroscopic signature can be considerably larger than $C$ itself: for $I=J=3/2$ the octupole contributions to $(\Delta_{10},\Delta_{21},\Delta_{32})$ are $(56,-28,8)C$. A 100-Hz constant thus gives interval shifts of $+5.6$, $-2.8$ and $+0.8$ kHz. The challenge is to isolate this pattern from other contributions to the measured intervals.

\subsection{Second-order hyperfine shifts}

The hyperfine interaction couples electronic states of the same parity and total angular momentum $F$. Writing the Hamiltonian and electronic energies in frequency units, the second-order shift for an electronic state $a$ with angular momentum $J$ and unperturbed energy $E_a$ is
\begin{equation}
 \Delta E^{(2)}_F=\sum_{b\ne a}
 \frac{\bigl|\langle aJ,I;F|H_{\rm hfs}|bJ_b,I;F\rangle\bigr|^2}
 {E_a-E_b}.
 \label{eq:second_order_unexpanded}
\end{equation}
Retaining M1, E2 and M3 components of $H_{\rm hfs}$ gives
\begin{equation}
\begin{aligned}
 \Delta E^{(2)}_F={}&\sum_{b\ne a}\frac{1}{E_a-E_b}\\
 &\times\left|\begin{aligned}
 &\mu\begin{Bmatrix}J&I&F\\I&J_b&1\end{Bmatrix}
 \frac{\langle aJ\|T_1^{(e)}\|bJ_b\rangle}
 {\begin{pmatrix}I&1&I\\-I&0&I\end{pmatrix}}\\
 &+\frac Q2\begin{Bmatrix}J&I&F\\I&J_b&2\end{Bmatrix}
 \frac{\langle aJ\|T_2^{(e)}\|bJ_b\rangle}
 {\begin{pmatrix}I&2&I\\-I&0&I\end{pmatrix}}\\
 &-\Omega\begin{Bmatrix}J&I&F\\I&J_b&3\end{Bmatrix}
 \frac{\langle aJ\|T_3^{(e)}\|bJ_b\rangle}
 {\begin{pmatrix}I&3&I\\-I&0&I\end{pmatrix}}
 \end{aligned}\right|^2.
\end{aligned}
 \label{eq:second_order_intro}
\end{equation}
The nuclear moments enter explicitly, and the double bars denote electronic reduced matrix elements. Only same-parity states with the same $F$ and $|J-J_b|\leq k\leq J+J_b$ contribute to a rank-$k$ amplitude. A small energy denominator enhances the shift, but its size also depends on the electronic matrix elements. The fine-structure partner often has the smallest denominator; other allowed states contribute through the same expression.

The angular projection in Eq.~(\ref{eq:first_order_C_extraction}) depends on the $F$-dependence of the energies, not on their perturbative order. Applying it to the second-order shifts gives the contribution that a first-order fit would assign to $C$:
\begin{equation}
\begin{aligned}
 \delta C={}&7\begin{pmatrix}I&3&I\\-I&0&I\end{pmatrix}
 \begin{pmatrix}J&3&J\\-J&0&J\end{pmatrix}\\
 &\times\sum_F(2F+1)(-1)^{I+J+F}
 \begin{Bmatrix}J&I&F\\I&J&3\end{Bmatrix}
 \Delta E^{(2)}_F.
\end{aligned}
 \label{eq:mix_projection}
\end{equation}
For $I=J=3/2$, the same interval combination in Eq.~(\ref{eq:C_from_intervals}) gives
\begin{equation}
\begin{aligned}
 \delta C={}&\bigl[5(\Delta E^{(2)}_1-\Delta E^{(2)}_0)\\
 &-4(\Delta E^{(2)}_2-\Delta E^{(2)}_1)\\
 &+(\Delta E^{(2)}_3-\Delta E^{(2)}_2)\bigr]/400.
\end{aligned}
\end{equation}
Consequently the value inferred from measured intervals is $C_{\rm eff}=C+\delta C$ to second order. Purely experimental data alone cannot distinguish the first-order octupole interaction from the second-order contribution with the same $F$-dependence.

Expanding the absolute square in Eq.~(\ref{eq:second_order_intro}) gives six products: M1--M1, M1--E2, E2--E2, M1--M3, E2--M3 and M3--M3, proportional to $\mu^2$, $\mu Q$, $Q^2$, $\mu\Omega$, $Q\Omega$ and $\Omega^2$, respectively. M1--M1 has zero projection onto $C$: coupling two rank-one tensors cannot produce rank three. The other products can contribute when their matrix-element selection rules are satisfied \cite{Schwartz1955,BeloyDerevianko2008,LiTangIn2024}. For the $p_{3/2}$--$p_{1/2}$ pair, the triangle rule excludes an M3 matrix element, leaving only M1--E2 and E2--E2. The calculation uses the standard atomic-state phases in which the electronic reduced matrix elements are real. For $I=3/2$ the two contributions are
\begin{equation}
\begin{aligned}
 \delta C={}&-\frac{\mu Q}{20\sqrt{15}\,[E(np_{3/2})-E(np_{1/2})]}\\
 &\times
 \langle np_{3/2}\|T_1^{(e)}\|np_{1/2}\rangle\\
 &\hspace{4.7em}\times\langle np_{3/2}\|T_2^{(e)}\|np_{1/2}\rangle\\
 &+\frac{Q^2}{200\,[E(np_{3/2})-E(np_{1/2})]}\\
 &\times\langle np_{3/2}\|T_2^{(e)}\|np_{1/2}\rangle^2.
\end{aligned}
 \label{eq:partner_C_explicit}
\end{equation}

These corrections are often comparable to the octupole term itself, as recognized in the early work of Schwartz \cite{Schwartz1955,Schwartz1957}. For $^{35}$Cl, an apparent $C_{\rm eff}=9.30$ Hz becomes $C=-6.95$ Hz after a 16.25-Hz correction: the correction exceeds twice the first-order octupole contribution and reverses its sign. Modern calculations likewise treat second-order shifts explicitly when extracting octupole moments \cite{BeloyDerevianko2008,LiTangIn2024}. A large correction can be subtracted if it is accurately calculated; reducing its size relative to the octupole signal makes that requirement less demanding.

The electronic sensitivity and hyperfine mixing are compared first in Secs.~\ref{sec:p_systems} and \ref{sec:charge_dependence}, followed in Sec.~\ref{sec:optical} by the measurement scheme and an assessment of the optical transitions and lifetimes needed for quantum logic readout. This ordering also retains ions that could be interrogated using other preparation or detection methods.

\section{Simple \texorpdfstring{$p$}{p}-electron and \texorpdfstring{$p$}{p}-hole systems}
\label{sec:p_systems}

\subsection{Electronic structure of the fine-structure doublet}

An $np^1$ ground configuration contains one $p$ electron outside closed subshells, while an $np^5$ configuration can be described as one missing electron, or hole, in a filled $p$ shell. Both give a $^2P_{1/2,3/2}$ fine-structure doublet. The $J=3/2$ component supports a diagonal octupole interaction, whereas the $J=1/2$ component does not. For a single $p$ electron, the $J=3/2$ level is the excited member of the doublet. For a single $p$ hole, it is the ground state.

The doublet isolates a specific source of hyperfine mixing: its $J=1/2$ partner couples to the $J=3/2$ spectroscopy state through both M1 and E2 interactions. This contribution can be evaluated from the doublet separation and two off-diagonal matrix elements. Other same-parity configurations generally lie farther away in energy. Increasing charge can increase those separations and suppress their contributions, although the hyperfine matrix elements grow as well. The balance is set by the matrix-element products divided by their energy denominators. The doublet contribution is calculated below, and higher radial excitations in the In-like sequence are examined in Sec.~\ref{sec:charge_dependence}.

\subsection{A screened relativistic estimate}

Many-body calculations across numerous elements and charge states require substantial computational work. A screened-electron model provides a common first estimate of the octupole factors and their charge dependence. Its predictions are compared with published many-body results below. Each valence orbital is represented by a Dirac spinor,
\begin{equation}
 \psi_{\kappa m}(\mathbf r)=\frac1r
 \begin{pmatrix}P_\kappa(r)\mathcal Y_{\kappa m}(\hat{\mathbf r})\\
 iQ_\kappa(r)\mathcal Y_{-\kappa m}(\hat{\mathbf r})\end{pmatrix},
 \label{eq:spinor_main}
\end{equation}
where $\mathcal Y_{\kappa m}$ are spinor spherical harmonics and $\int(P_\kappa^2+Q_\kappa^2)dr=1$. The angular quantum numbers are $\kappa=1$ for $p_{1/2}$ and $\kappa=-2$ for $p_{3/2}$. Both orbitals solve the Dirac equation in the same central potential, in atomic units,
\begin{equation}
 V(r)=-\frac1r\left[q+1+\frac{Z-q-1}{(1+\beta r)^2}\right].
 \label{eq:potential_main}
\end{equation}
Screening enters through $\beta$: the potential tends to $-Z/r$ near the nucleus and $-(q+1)/r$ outside the core. The latter is the charge seen by an electron outside all other electrons of the ion. The parameter $\beta$ is fitted to the fine-structure separation, and the hyperfine matrix elements are evaluated with the resulting orbitals. Numerical solution and alternative potential shapes are specified in the Supplemental Material \cite{SupplementalMaterial}.

The M1 and M3 electronic operators contain the Dirac velocity matrix and inverse radial powers $r^{-2}$ and $r^{-4}$, respectively. Their diagonal $p_{3/2}$ matrix elements therefore contain
\begin{equation}
 \mathcal I_2=\int_0^\infty PQr^{-2}\,dr,\qquad
 \mathcal I_4=\int_0^\infty PQr^{-4}\,dr.
\end{equation}
The E2 operator contains $r^{-3}$ and gives integrals of $(P_aP_b+Q_aQ_b)r^{-3}$. Off-diagonal magnetic integrals replace $2PQ$ by $P_aQ_b+Q_aP_b$; their angular factors are given in the supplement. Following Schwartz \cite{Schwartz1955,Schwartz1957}, define
\begin{equation}
 S=\frac{3}{2Z^2}\frac{\mathcal I_4}{\mathcal I_2},
 \label{eq:radial_ratio}
\end{equation}
Here the radial integrals are evaluated with radii in atomic units. The normalization is chosen so that $S$ approaches unity for a nonrelativistic electron in an unscreened Coulomb field as its binding energy tends to zero. For the screened relativistic orbitals used here, $S$ is calculated directly from the radial integrals. The valence magnetic-dipole and magnetic-octupole interactions sample the same $p_{3/2}$ orbital through $\mathcal I_2$ and $\mathcal I_4$, respectively. Their ratio therefore depends on the ratio of these integrals and known angular coefficients. With the nuclear $g$ factor $g_I=\mu/(I\muN)$, evaluating the $p_{3/2}$ angular factors in the conventions adopted here gives
\[
 \frac{C/\Omega}{(A/g_I)^{(v)}}
 =\frac{3}{14\muN a_0^2}
   \frac{\mathcal I_4}{\mathcal I_2}
 =\frac{Z^2S}{7\muN a_0^2},
\]
where $a_0$ is the Bohr radius and both hyperfine constants are expressed in the same frequency units. The second equality follows directly from the definition of $S$. The superscript $v$ denotes the valence contribution to the magnetic-dipole constant.

Expressing $C/\Omega$ in $\kunit$ and $(A/g_I)^{(v)}$ in MHz gives
\begin{equation}
 \frac{[C/\Omega]_{\kunit}}
      {[(A/g_I)^{(v)}]_{\mathrm{MHz}}}
 =\frac{10^3\,\mathrm b}{7a_0^2}Z^2S
 =5.10152\times10^{-6}Z^2S.
 \label{eq:dipole_octupole_main}
\end{equation}
The numerical coefficient thus contains the angular factor and the conversion of area and frequency units. This relation allows the octupole electronic factor to be estimated from the valence dipole contribution and the calculated radial ratio. Its explicit $Z^2$ dependence describes the additional sensitivity of the octupole interaction to the orbital near the nucleus, with screening and relativistic effects entering through $S$.

The measured magnetic-dipole constants contain both valence and core-polarization contributions, so $(A_{3/2}/g_I)^{(v)}$ is not directly known. We denote this unknown valence contribution by $V_1\equiv(A_{3/2}/g_I)^{(v)}$. Following the Schwartz treatment, represent the effective core-spin contribution by a common amplitude $c_s$. The two measured doublet constants then satisfy
\begin{align}
 A_{1/2}/g_I&=\rho V_1-c_s/3,\\
 A_{3/2}/g_I&=V_1+c_s/3,
\end{align}
where the screened orbitals determine the ratio of the valence dipole factors,
\begin{equation}
 \rho=-\frac52
 \frac{\mathcal I_2(p_{1/2})}{\mathcal I_2(p_{3/2})}.
\end{equation}
Adding the two measured constants eliminates $c_s$ and determines the unknown valence amplitude:
\begin{equation}
 V_1=\frac{(A_{1/2}+A_{3/2})/g_I}{1+\rho}.
\end{equation}
Using $V_1$ for the valence dipole factor in Eq.~(\ref{eq:dipole_octupole_main}) gives $[C/\Omega]_{\kunit}=5.10152\times10^{-6}Z^2S[V_1]_{\mathrm{MHz}}$. The procedure removes the assumed effective core-spin contribution; other core responses remain outside this approximation. The comparisons with coupled-cluster calculations below test its accuracy for Ga and In.

\subsection{Comparison with relativistic many-electron calculations}
\label{sec:many_electron_benchmarks}

Neutral Ga and In have measured magnetic-dipole hyperfine constants $A$ for both fine-structure levels, and Li and Tang have calculated their hyperfine interactions using relativistic coupled-cluster theory \cite{LiTangGa2026,LiTangIn2024}. The experimental constants $A_{1/2}$ and $A_{3/2}$ determine the valence amplitude $V_1$, while the fine-structure-fitted orbitals determine $S$ and $\rho$. Table~\ref{tab:neutral_benchmark} compares the resulting octupole electronic factors with the published coupled-cluster values and also gives the fine-structure-partner second-order corrections discussed below.

\begin{table}[t]
\caption{Neutral-atom benchmarks for Ga $4p_{3/2}$ and In $5p_{3/2}$. Octupole electronic factors $C/\Omega$ are in $\kunit$ and fine-structure-partner corrections $\delta C$ are in Hz. The relative difference is $\Delta=100(X_{\rm screened}/X_{\rm CC}-1)$. Coupled-cluster (CC) electronic factors and their quoted uncertainties are from Refs.~\cite{LiTangGa2026,LiTangIn2024}. The partner corrections are recomputed from their published matrix elements using the same nuclear moments and energy denominators as the screened calculation.}
\label{tab:neutral_benchmark}
\begingroup
\setlength{\tabcolsep}{4pt}
\begin{ruledtabular}
\begin{tabular}{llrrr}
System & Quantity & Screened & CC & $\Delta$ (\%)\\
\hline
Ga & $C/\Omega$ & 0.641 & 0.711(11) & $-9.8$\\
In & $C/\Omega$ & 2.991 & 3.250(97) & $-8.0$\\
\hline
$^{69}$Ga & $\delta C$ & $-42.57$ & $-37.13$ & $+14.7$\\
$^{115}$In & $\delta C$ & $-1550.91$ & $-1360.65$ & $+14.0$\\
\end{tabular}
\end{ruledtabular}
\endgroup
\end{table}

The coupled-cluster calculations are expected to be more accurate than the screened estimates because they explicitly treat electron correlation. Nevertheless, the Ga and In octupole factors agree at roughly the 10\% level: the screened values are 9.8\% and 8.0\% lower, respectively. This agreement supports using the model to estimate interaction strengths and compare trends along the isoelectronic sequences. The 8--10\% differences for these two neutral atoms are not an uncertainty estimate for other elements or charge states, where electron correlation may differ. Comparable accuracy for other elements and ions must be tested with further many-body calculations.

For second-order mixing, the magnetic-dipole operator is constrained using the measured constants $A_{1/2}$ and $A_{3/2}$, and the electric-quadrupole operator using the measured constant $B$. The comparison in Table~\ref{tab:neutral_benchmark} retains only $4p_{1/2}$ as the intermediate state for Ga $4p_{3/2}$ and $5p_{1/2}$ for In $5p_{3/2}$. With the same nuclear moments and energy denominators, the screened corrections are about 14--15\% larger in magnitude than those obtained from the coupled-cluster matrix elements, mainly because of the magnetic off-diagonal matrix element.

The Ga and In benchmarks test the octupole and mixing predictions for neutral atoms. To assess the underlying screened orbitals in ions, we now compare their unadjusted diagonal M1 and E2 electronic factors with correlated calculations for the B-like and Al-like sequences, for which systematic reference data are available. These lower-order factors test the radial description and the importance of correlation; they do not directly benchmark the octupole factor. In the B-like sequence, Dutta and Majumder find that correlation corrections to the Dirac--Fock magnetic-dipole constants decrease with increasing charge and are larger for $J=3/2$ than for $J=1/2$ \cite{DuttaMajumder2012}. This supports treating correlation as a correction to a central-field calculation for these states. Table~\ref{tab:ionic_benchmarks} summarizes comparisons for the seven B-like candidates Na$^{6+}$--Cl$^{12+}$ and the nine Al-like candidates Ar$^{5+}$--Fe$^{13+}$. The B-like reference values are the multiconfiguration Dirac--Hartree--Fock (MCDHF) and relativistic configuration-interaction results of Verdebout \emph{et al.}\ \cite{Verdebout2014}. The Al-like values are from Wang \emph{et al.}'s MCDHF calculations, including correlation, Breit and QED corrections \cite{WangAl2023}. All comparisons use unadjusted screened factors.

\begin{table}[t]
\caption{Ionic benchmarks: percentage by which the unadjusted screened electronic factors lie below the published correlated values. Each entry is the range of $100(1-X_{\rm screened}/X_{\rm ref})$ across the stated ions; the ranges describe variation between ions. The B-like comparison covers seven ions, Na$^{6+}$--Cl$^{12+}$, using Ref.~\cite{Verdebout2014}. The Al-like comparison covers nine ions, Ar$^{5+}$--Fe$^{13+}$, using Ref.~\cite{WangAl2023}.}
\label{tab:ionic_benchmarks}
\begingroup
\setlength{\tabcolsep}{4pt}
\begin{ruledtabular}
\begin{tabular}{lrrr}
Sequence & $A_{1/2}/g_I$ & $A_{3/2}/g_I$ & $B/Q$\\
\hline
B-like & 9.1--17.1 & 7.9--15.8 & 5.0--12.7\\
Al-like & 2.8--4.4 & 7.7--10.9 & 2.3--4.8\\
\end{tabular}
\end{ruledtabular}
\endgroup
\end{table}

The screened factors lie below the correlated values for all three quantities in both sequences. Agreement improves with charge in the Al-like sequence and generally in the B-like sequence. For B-like Al$^{8+}$ the screened potential was fitted to a published splitting of 4500~cm$^{-1}$, whereas the reference calculation gives 4899.11~cm$^{-1}$. Its deviation therefore reflects different energy constraints as well as differences in the electronic-structure treatment. Taken together, these comparisons support the screened model for estimating interaction scales and charge trends, with deviations of about 5--20\% in the tested ionic magnetic-dipole factors.

Using both Al-like MCDHF magnetic-dipole factors to determine the valence and effective core-spin contributions raises the estimated octupole factors by 3.7--5.9\%. These lower-order calculations therefore provide a modest refinement of the estimated octupole factors. The supplement gives the ion-by-ion comparisons, the adjusted Al-like octupole factors and the changes in the second-order coefficients.

\subsection{Tests with other electronic configurations}
\label{sec:other_model_tests}

The same calculation can be applied to a single $d$ electron or hole. In the nonrelativistic limit, both octupole factors are proportional to $\langle r^{-5}\rangle$, and a common $d$ radial orbital gives
\begin{equation}
 \frac{(C/\Omega)_{nd_{3/2}}^{\rm val}}
 {(C/\Omega)_{nd_{5/2}}^{\rm val}}=\frac{12}{5}.
 \label{eq:d_ratio}
\end{equation}
A single $d$ hole has the same magnetic-octupole angular sign as the corresponding electron. Screening and relativistic radial differences modify the magnitudes and the doublet ratio; the supplement gives calculations for eight $d^1$ and $d^9$ systems.

Ba$^+$ shows why this radial estimate does not suffice for the final electronic factor. Fitting the observed fine-structure interval gives $C/\Omega=+0.392$ and $+0.140\,\kunit$ for $5D_{3/2}$ and $5D_{5/2}$, respectively. The many-body factors used by Lewty \textit{et al.}\ are $+0.584(6)$ and $-0.25(1)\,\kunit$ in the corresponding octupole convention \cite{Lewty2013}. The simple estimate is about one-third low for $D_{3/2}$ and has the wrong sign for $D_{5/2}$. Large, cancelling correlation contributions to the latter are explicit in the earlier calculation of Beloy \textit{et al.}\ \cite{BeloyBa2008}. Correlations also reverse both $D$-state signs in neutral Sc \cite{deGrooteSc2022}.

The neutral alkaline-earth $nsnp\,{}^3P_2$ state provides a different test. Its stretched state contains an $ns_{1/2}$ electron with $m=1/2$ and an $np_{3/2}$ electron with $m=3/2$. The $s$ electron has no diagonal rank-three matrix element, so within this configuration
\begin{equation}
 (C/\Omega)_{nsnp\,{}^3P_2}^{\rm val}
 =(C/\Omega)_{np_{3/2}}^{\rm val}.
 \label{eq:triplet_identity}
\end{equation}
This identity allows us to test whether an energy-constrained $p$ orbital also provides a useful estimate in a two-valence-electron configuration. For each atom we calculate the $p_{3/2}$ radial integral using a screened potential fitted to the ${}^3P_2-{}^3P_0$ separation, and repeat the calculation with both that separation and the removal energy as constraints. We evaluate the valence octupole factor directly and compare it with the correlated ${}^3P_2$ factor in Table~\ref{tab:triplet_test}. In contrast to the single-$p$ doublet, the measured $A({}^3P_2)$ contains contributions from both valence electrons; without separating them it cannot be used to normalize the $p$ orbital. The comparison therefore tests the energy-fitted model without a dipole normalization.

\begin{table}[tb]
\caption{Octupole factors for neutral $nsnp\,{}^3P_2$ states, in $\mathrm{Hz}/(\muN\,\mathrm b)$. The screened estimates fit either the triplet fine structure (FS) or both fine structure and removal energy. The last column gives the configuration-interaction plus many-body perturbation theory results of Beloy \textit{et al.}\ \cite{BeloyGeneral2008}. The Be joint fit fails the energy constraints.}
\label{tab:triplet_test}
\begin{ruledtabular}
\begin{tabular}{lrrr}
Atom & FS fit & Both energies & CI+MBPT\\
Be & 0.175 & --- & 0.489\\
Mg & 14.3 & 13.3 & 17.1\\
Ca & 72.2 & 64.9 & 70.3\\
Sr & 559 & 500 & 530\\
Ra & 10400 & 9580 & ---\\
\end{tabular}
\end{ruledtabular}
\end{table}
The Mg--Sr estimates reproduce the strong growth and approximate magnitudes of the correlated factors (Table~\ref{tab:triplet_test}); the accepted energy fits differ from them by about 3--23\%. For Be, the restricted screened potential does not reproduce the removal energy and triplet splitting simultaneously within the tested parameter bounds. No joint-fit estimate is therefore reported; the two single-energy estimates differ by a factor of 4.4. Even in Sr, the published electronic factor changes from 354 to 530 $\mathrm{Hz}/(\muN\,\mathrm b)$ when many-body corrections are added \cite{BeloyGeneral2008}. Agreement with an energy-fitted potential can thus include compensation for omitted correlations. These comparisons support using the simple model to estimate scales and trends, while explaining why its performance depends on the electronic configuration.

\section{Charge dependence of octupole sensitivity and hyperfine mixing}
\label{sec:charge_dependence}

Along an isoelectronic sequence, increasing nuclear charge contracts the electronic orbitals and changes the fine-structure separation while preserving the valence configuration. The $np^1$ and $np^5$ sequences with $n=2$--6 therefore provide a common setting in which to compare the growth of the octupole interaction with that of second-order hyperfine mixing. Both members of each doublet are calculated in the same screened potential, fitted to the adopted fine-structure separation.

Where an independent octupole electronic factor is available for a reference species, it sets the absolute scale for the sequence. The factor for another member is obtained from
\begin{equation}
 \left(\frac{C}{\Omega}\right)_i
 =
 \left(\frac{C}{\Omega}\right)_{\rm ref}
 \frac{\mathcal I_4^{(i)}}{\mathcal I_4^{({\rm ref})}},
 \label{eq:sequence_normalization}
\end{equation}
so that the predicted variation along the sequence follows from the calculated radial integrals. The Ga-like and In-like sequences use the published neutral-atom coupled-cluster factors. For the Cl-like and Br-like sequences, the reference factors are the neutral-atom estimates constrained by measured magnetic-dipole hyperfine constants, as described above. The remaining sequences, including I-like, use the uncalibrated screened-model factors. This scaling assumes that correlation and core polarization modify the screened octupole factor by approximately the same fraction along the isoelectronic sequence.

\begin{figure*}[t]
\includegraphics[width=\textwidth]{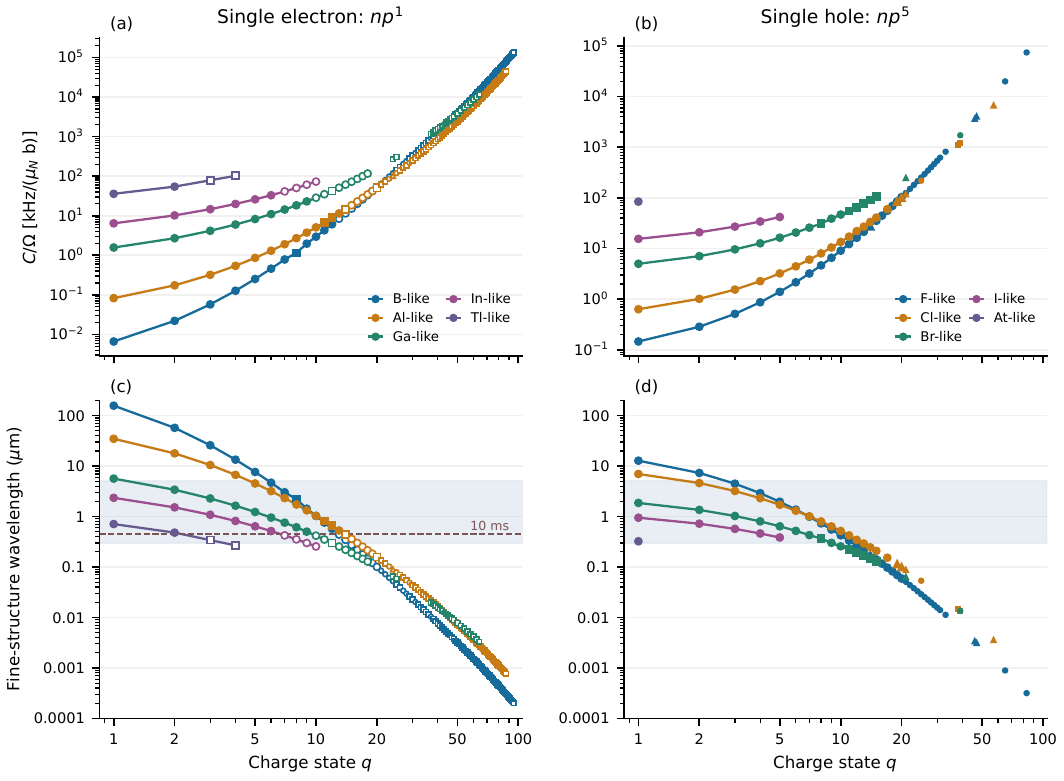}
\caption{Octupole electronic factors (a,b) and fine-structure wavelengths (c,d) across the ionic $p$-electron and $p$-hole sequences with adopted intervals: 318 doublets with adopted published intervals; 67 of these doublets form the experimental candidate set. Panels (c,d) and the wavelength and lifetime selection markers are discussed in Sec.~\ref{sec:optical_lifetimes}. Squares mark calculated intervals and triangles mark isoelectronic fits in the compilation. The charge axes are logarithmic. Lines connect consecutive charge states only; unfilled gaps have no adopted interval. Absolute factors use the sequence normalizations stated in the text and summarized in the Supplemental Material. Pr$^{10+}$ has intervening $4f$ levels, discussed in the supplement. Endpoints distinguish a ground-configuration change, a disputed assignment, and the last verified numerical input in the adopted sources.}
\label{fig:allp}
\end{figure*}

Figure~\ref{fig:allp}(a,b) shows the octupole electronic factors for 318 doublets with published inputs, using evaluated energies where available and published calculations otherwise \cite{NISTASD,ArtemyevB2013,SafronovaAl2001,VolotkaF2019,FanGa2012,VongLevels2026,AggarwalBr2015}. The B-like and Al-like numerical tables reach $Z=100$, F-like measurements reach U$^{83+}$, and the adopted Ga-like table reaches Am$^{64+}$. Missing intervals are left as gaps. The In-like $5p$ ground configuration persists through Pr$^{10+}$ and is replaced by $4f$ in Nd$^{11+}$. For I-like ions we end the candidate sequence at Ce$^{5+}$. In Pr$^{6+}$, the evaluated $5p^4 4f$ ground configuration conflicts with calculations assigning $5p^5$ \cite{NISTASD,Carvajal2023}. We therefore do not extend the sequence beyond Ce$^{5+}$. Other endpoints denote verified numerical coverage, not established configuration changes; the supplement and accompanying atomic data record their reasons. These extensions illustrate the model's charge dependence. High-$Z$ factors remain estimates with uncontrolled correlation, finite-nuclear-size and radiative corrections.

The calculated octupole factor increases with ionic charge in every sequence containing more than one selected ion (Fig.~\ref{fig:allp}(a,b)). Increasing ionic charge along an isoelectronic sequence strengthens the nuclear attraction and increases the valence-electron density near the nucleus. The high inverse power of radius in the octupole integral makes this contraction especially effective. For example, the In-like factor grows by about a factor of five between Sn$^+$ and Cs$^{6+}$.

Increasing the valence-electron density near the nucleus also strengthens the off-diagonal hyperfine interactions. The second-order correction need not decrease in absolute size. To compare its electronic charge dependence with octupole sensitivity, the nuclear moments are factored out, giving
\begin{equation}
 \delta C[\mathrm{Hz}]=D_{12}\left(\frac{\mu}{\muN}\right)\left(\frac{Q}{\mathrm b}\right)+D_{22}\left(\frac{Q}{\mathrm b}\right)^2,
 \label{eq:mixcoeff}
\end{equation}
Here $D_{12}$ describes magnetic-dipole--electric-quadrupole interference and $D_{22}$ the quadrupole--quadrupole contribution for the chosen nuclear spin. These coefficients are calculated from the fine-structure partner alone. Both are needed for interpreting the fitted octupole constant; their signed values and the convention for subtracting them from the apparent $C$ are given in the supplement.

\begin{figure*}[t]
\includegraphics[width=\textwidth]{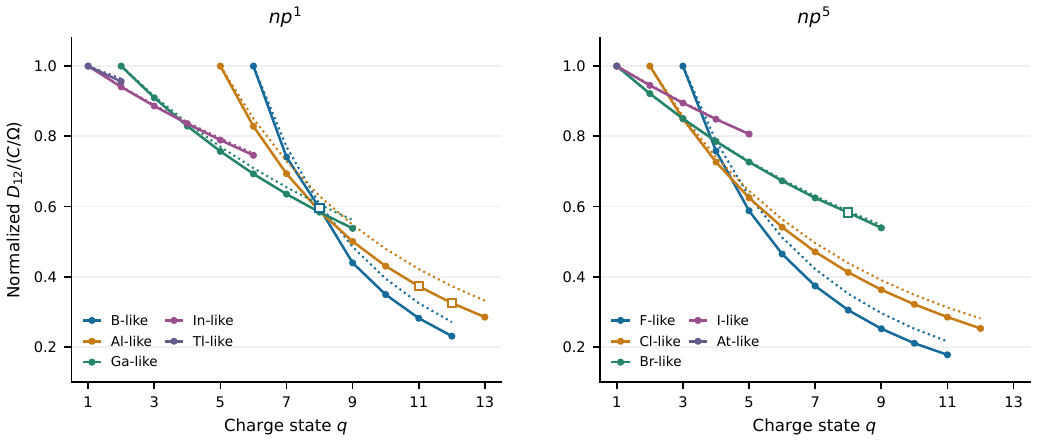}
\caption{Magnetic-dipole--electric-quadrupole second-order coefficient relative to octupole sensitivity, normalized to the first selected ion of each sequence. The 67 candidate doublets defined in Sec.~\ref{sec:optical_lifetimes} are shown. Solid segments join consecutive selected charge states of the screened same-doublet calculation; dotted curves show the approximate $Z^{-3}$ dependence discussed in the text. The plotted nuclear spin is $I=3/2$, and its angular factor cancels in the ratio within a sequence. The curves exclude nuclear-moment ratios and are not isotope-specific fractional shifts.}
\label{fig:relative_mixing}
\end{figure*}

Within this model, the magnitude of $D_{12}$ grows more slowly than that of $C/\Omega$ along each of the nine sequences containing more than one selected ion. Figure~\ref{fig:relative_mixing} shows this by dividing their ratio by its value for the first selected ion. The fine-structure-partner M1--E2 contribution per unit octupole sensitivity therefore becomes smaller along these sequences, even where the absolute second-order coefficient grows. The size of this reduction depends strongly on the sequence and the selected charge range: the normalized ratio reaches 0.18 in the F-like sequence, 0.75 in the In-like sequence and 0.96 in the two-member Tl-like sequence. For a particular isotope, the fractional correction also contains $\mu Q/\Omega$, $Q^2/\Omega$ and the spin-dependent angular factors. Additional same-parity states contribute according to Eq.~(\ref{eq:second_order_intro}); their energy denominators and matrix elements must be assessed separately. Figure~\ref{fig:relative_mixing} shows the M1--E2 coefficient, not the E2--E2 term or the complete sum over intermediate states.

A Coulomb-core estimate gives a simple interpretation \cite{Schwartz1955,Schwartz1957}. If the common near-core amplitude is denoted by $X$, the dipole and quadrupole matrix elements scale approximately as $X$, the fine-structure separation as $ZX$, and the octupole factor as $Z^2SX$. Their combination gives $D_{12}/(C/\Omega)\propto Z^{-3}$ when $S$ changes little. Within the experimentally selected ranges, the heavier sequences approximately follow this expectation, while screening and penetration lead to stronger departures in the light ones. The high-charge extension also includes substantial relativistic changes and is not described by a universal $Z^{-3}$ law. The power count applies along a fixed-$np$ sequence.

The decreasing relative contribution of the fine-structure partner is useful for nuclear-moment extraction only if additional electronic states do not introduce comparable mixing. We use the In-like sequence to test this assumption, since both level data for several ions and correlated off-diagonal matrix elements for neutral In are available. First we look for additional small energy denominators; then we estimate the contributions of higher radial excitations and test their sensitivity to the discrepancies between screened and correlated matrix elements.

\begin{figure*}[t]
\includegraphics[width=\textwidth]{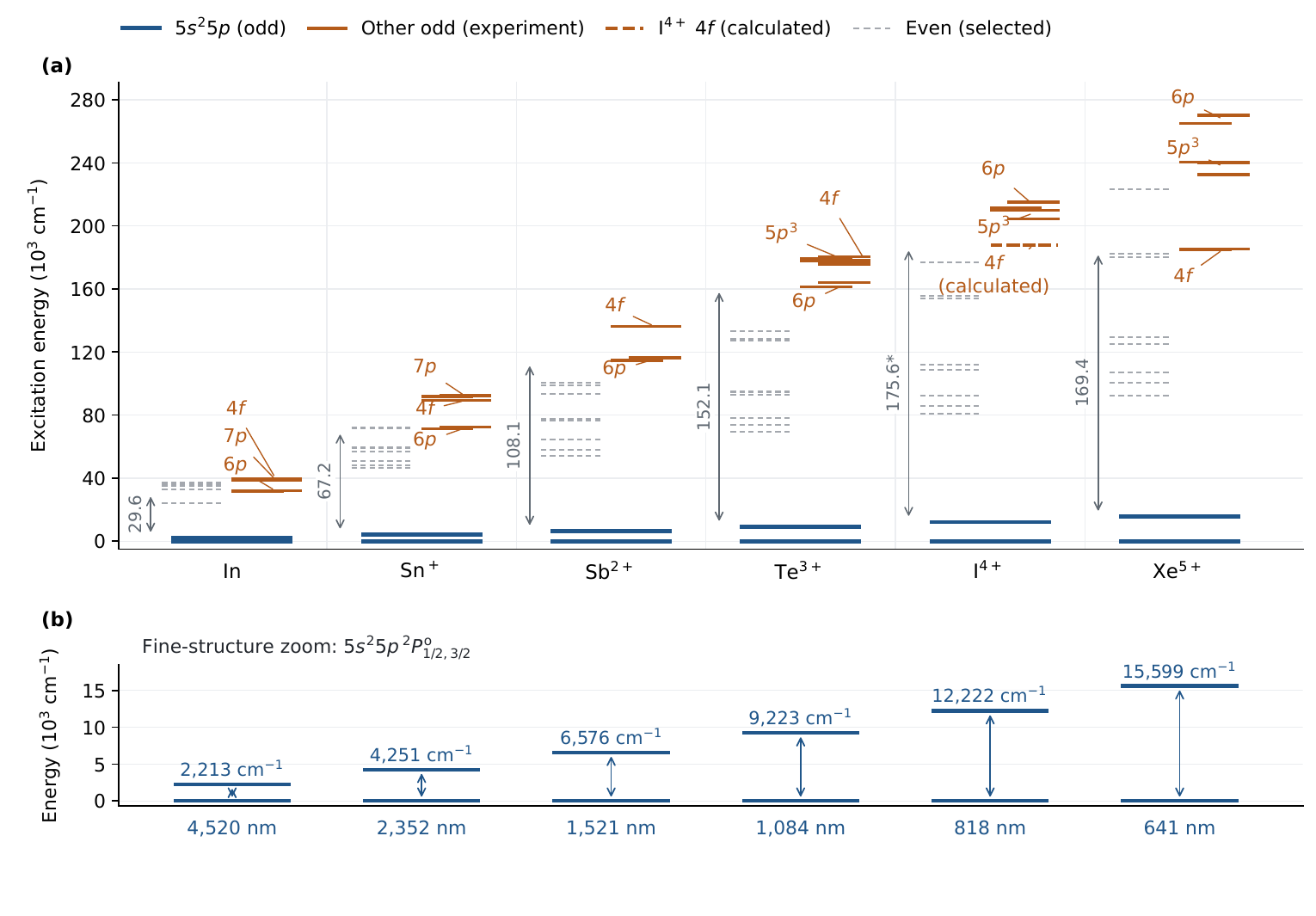}
\caption{Selected levels of the In-like sequence. (a) The odd $5s^2 5p$ ground doublet (blue), additional odd-parity levels (orange), and selected even-parity levels (grey dashed), relative to each species' ground level. Labels $6p$, $7p$ and $4f$ imply a $5s^2$ core. Solid orange levels use experimental/evaluated energies from NIST ASD and published analyses \cite{NISTASD,HarisSn2014,GallardoXe2015,TeIV2026}; dashed orange I$^{4+}$ $4f$ levels are calculated \cite{VongLevels2026}. Grey arrows give the gap from $5p_{3/2}$ to the lowest displayed extra odd-parity level, in $10^3$~cm$^{-1}$; the asterisk marks the calculated I$^{4+}$ gap. (b) Expanded ground fine structure and vacuum wavelengths. Only same-parity states can contribute to electromagnetic hyperfine mixing; angular-momentum selection rules further restrict the allowed intermediate states. The displayed levels are not a complete spectrum.}
\label{fig:in_levels}
\end{figure*}

Figure~\ref{fig:in_levels} shows that the fine-structure interval increases from 2213 to 15599~cm$^{-1}$ between In and Xe$^{5+}$, while the gap from $5p_{3/2}$ to the lowest displayed additional odd-parity state increases from approximately $2.96\times10^4$ to $1.69\times10^5$~cm$^{-1}$. The latter gap remains 11--17 times the fine-structure splitting. Even-parity levels cannot mix with the ground doublet through the electromagnetic hyperfine interaction. Thus the displayed levels show no additional small denominator over this range. Whether this separation actually makes the other contributions small depends on the off-diagonal hyperfine matrix elements, which we examine next for radial excitations.

To estimate the additional M1--E2 contribution, we calculate the higher $p$ and $f$ orbitals in the same screened potential and sum the products of their M1 and E2 matrix elements with $5p_{3/2}$, divided by the corresponding energy denominators. We use measured separations where available, include six higher $p$ shells and six $f$ shells, and extrapolate the remaining bound-state tail from the highest calculated shells.

A potential weakness of this estimate is the correlation dependence of the off-diagonal matrix elements. For neutral In, reproducing the coupled-cluster values \cite{LiTangIn2024} requires factors of 1.72 and 1.19 for the screened M1 and E2 fine-structure-partner matrix elements. For $6p_{1/2}$ and $6p_{3/2}$, the M1 factors are $-0.69$ and 1.33, respectively, and the E2 factors differ from unity by less than 1\%. To test the robustness of the charge trend, we repeat the calculation with these factors fixed along the sequence, applying the $6p$ factors also to higher $p$ orbitals of the same angular momentum and leaving the $f$ orbitals unadjusted.

For Sn$^+$ through Cs$^{6+}$, higher radial states contribute about 1--2\% of the fine-structure-partner M1--E2 correction in the unadjusted model and 3--6\% in the rescaled model. Both estimates give a decrease of approximately one quarter in the combined M1--E2 contribution relative to the octupole factor, for fixed nuclear moments and spin. The higher radial excitations therefore do not erase the calculated improvement with charge in this sequence. The two estimates are a sensitivity test rather than a theoretical error bound. In particular, mixing with other configurations (including the $5p^3$ levels in Fig.~\ref{fig:in_levels}) and continuum contributions remain to be quantified before a precision extraction of $\Omega$.

\section{Quantum logic measurement and experimental access}
\label{sec:optical}

\subsection{A common spectroscopy and optical-control scheme}
\label{sec:measurement_scheme}

The fine-structure doublets studied above provide both the octupole-sensitive state and an optical transition for quantum logic. For $I\geq3/2$, the $J=3/2$ manifold contains four hyperfine levels, $F=I-3/2,\ldots,I+3/2$. RF or microwave interrogation of the three adjacent intervals determines the apparent octupole constant. The $J=1/2$ partner has two hyperfine levels, $F'=I\pm1/2$. The M1 selection rules $\Delta F=0,\pm1$ and $\Delta m_F=0,\pm1$ connect each of the four spectroscopy levels to at least one partner level. Even the $F=0$ level for $I=3/2$ is accessible via $F'=1$. This common angular-momentum structure gives the same set of preparation and detection routes throughout the sequences; the transition frequencies and strengths are ion dependent.

The ordering of the doublet matters. In $p^1$ ions, the $J=3/2$ spectroscopy state is excited and must survive preparation and interrogation. The stretched upper $F=I+3/2$, $m_F=F$ state has a unique spontaneous M1 decay destination in the lower manifold, which can assist state preparation. In $p^5$ ions, spectroscopy instead takes place in the electronic ground state. Its lifetime does not restrict interrogation, although population transferred to the auxiliary $J=1/2$ state can decay into several ground-manifold sublevels and must be reset.

\begin{figure*}[t]
\includegraphics[width=.90\textwidth]{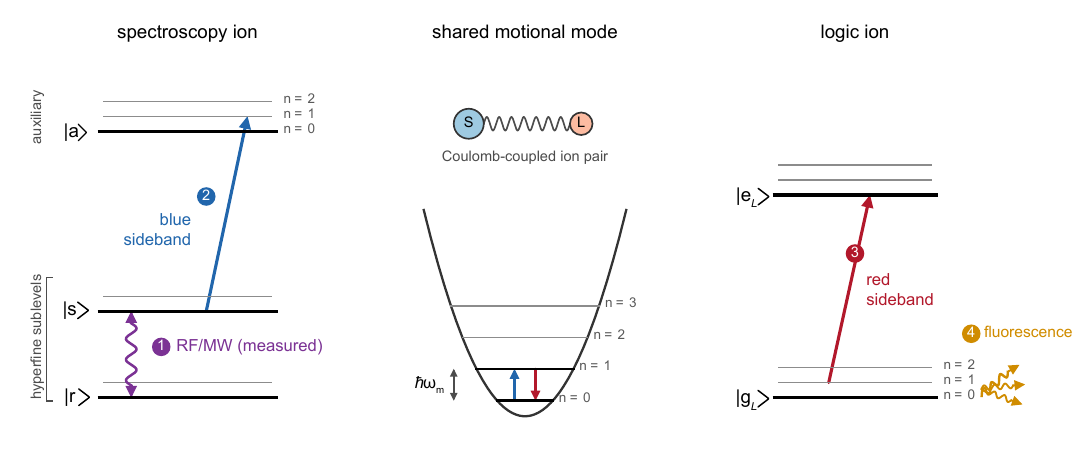}
\caption{Schematic of quantum logic-assisted hyperfine spectroscopy using a fine-structure transition of the spectroscopy ion. The shared motional mode is initially prepared in $n=0$, and the logic ion in $|g_L\rangle$. (1) RF or microwave interrogation transfers population between the hyperfine sublevels $|r\rangle$ and $|s\rangle$. (2) A resolved blue-sideband pulse transfers population from $|s\rangle$ to the auxiliary level $|a\rangle$, adding one quantum to the shared motional mode. (3) A red-sideband pulse on the logic ion converts the motional excitation into an internal excitation from $|g_L\rangle$ to $|e_L\rangle$. (4) State-dependent fluorescence of the logic ion reveals the outcome of the interrogation. The illustrated electronic level ordering corresponds to an $np^5$ system. For $np^1$ systems, the mapping onto motion can instead be realized through red-sideband stimulated emission. The RF or microwave frequency determines the measured hyperfine interval. Level spacings are schematic.}
\label{fig:sequence}
\end{figure*}

Figure~\ref{fig:sequence} shows how the fine-structure M1 transition can be used to detect a hyperfine population without a cycling transition on the spectroscopy ion. After preparation and RF or microwave interrogation of the desired interval, a resolved optical sideband pulse maps the population of a selected sublevel onto the shared motional mode of the two ions: $|s,0\rangle\rightarrow|a,1\rangle$. For a $p^5$ system this can be blue-sideband absorption; for $p^1$ it can be red-sideband stimulated emission. A red-sideband pulse on the logic ion converts the phonon into an internal excitation, which is detected by fluorescence \cite{Schmidt2005}. The RF or microwave frequency, rather than the frequency of the optical transfer, determines the hyperfine interval. Feasibility requires spectrally selective control of the hyperfine components and sufficiently fast sideband pulses compared with the lifetime of the upper level.

\subsection{Interrogation time and optical access}
\label{sec:optical_lifetimes}

The expected octupole signals set a useful scale for the interrogation time. For a 5-ms interrogation the Fourier-limited full width at half maximum is about 100 Hz for Ramsey spectroscopy with short pulses or 160 Hz for a rectangular Rabi $\pi$ pulse. If a line centre can be determined to one twentieth of the width, the interval uncertainty is 5--8 Hz; for $I=J=3/2$ and equal independent interval uncertainties, Eq.~(\ref{eq:C_from_intervals}) gives $\sigma_C=\sqrt{42}\,\sigma_\nu/400\simeq0.08$--0.13 Hz. This is an illustrative statistical precision, not an uncertainty budget. It is already well below the first-order constants anticipated in Sec.~\ref{sec:requirements}. In ground-state $p^5$ systems, longer interrogation can improve precision provided differential Zeeman shifts and other decoherence are controlled, for example through field-insensitive transitions or co-magnetometry \cite{Rehmert2026}.

For excited $p^1$ spectroscopy states, spontaneous decay competes with the interrogation. A 10-ms lifetime gives 61\% survival over 5 ms, before preparation and readout overheads are included. We therefore use 10 ms as an illustrative screening threshold for the excited spectroscopy state, rather than a fundamental QLS requirement. In an isolated fine-structure doublet the upper-state lifetime is approximately the inverse M1 rate, which in the $LS$ limit is $A_{\rm M1}\simeq9\times10^9/\lambda_{\rm nm}^3$ s$^{-1}$ for $p^1$ and $1.8\times10^{10}/\lambda_{\rm nm}^3$ s$^{-1}$ for $p^5$. The E2 decay gives a small additional contribution; intervening levels can open other decay channels. In $p^5$ ions the upper-state lifetime matters for optical mapping but is not a limit on the RF interrogation. Ar$^{13+}$, for which QLS near 441 nm has been demonstrated, illustrates that useful optical control is possible close to or outside this illustrative lifetime threshold \cite{Micke2020}.

Figure~\ref{fig:allp}(c,d) combines these lifetime estimates with the fine-structure wavelengths. We select ions with wavelengths between 300 and 5000 nm and, for $p^1$, an estimated spectroscopy-state lifetime of at least 10 ms. The shaded regions indicate the wavelength window and the dashed line in panel (c) indicates the lifetime threshold. These criteria identify 67 candidate ion--charge combinations in 43 elements, 31 of which have a naturally occurring isotope with $I\geq3/2$. Radioactive isotopes extend the nuclear coverage. The criteria are intended to identify systems worth investigating, not to establish that QLS has been demonstrated in them. A particular experiment requires an assessment of ion production, total radiative lifetimes, sideband coupling strengths, state preparation and reset.

\section{Conclusions and outlook}

We have examined whether the electronic configurations available in higher charge states can extend nuclear magnetic-octupole spectroscopy while improving the separation of the octupole signal from higher-order hyperfine mixing. The single-$p$-electron and single-$p$-hole sequences provide a particularly attractive setting for both objectives. Their $J=3/2$ states support the octupole interaction, and their fine-structure partners provide an optical interface for quantum logic while the hyperfine intervals are measured with RF or microwave spectroscopy. A survey of optical wavelengths and estimated radiative lifetimes identifies 67 candidate ions in 43 elements. The $p^5$ systems are especially attractive because their octupole-sensitive state is the electronic ground state.

\begin{figure*}[t]
\includegraphics[width=.94\textwidth]{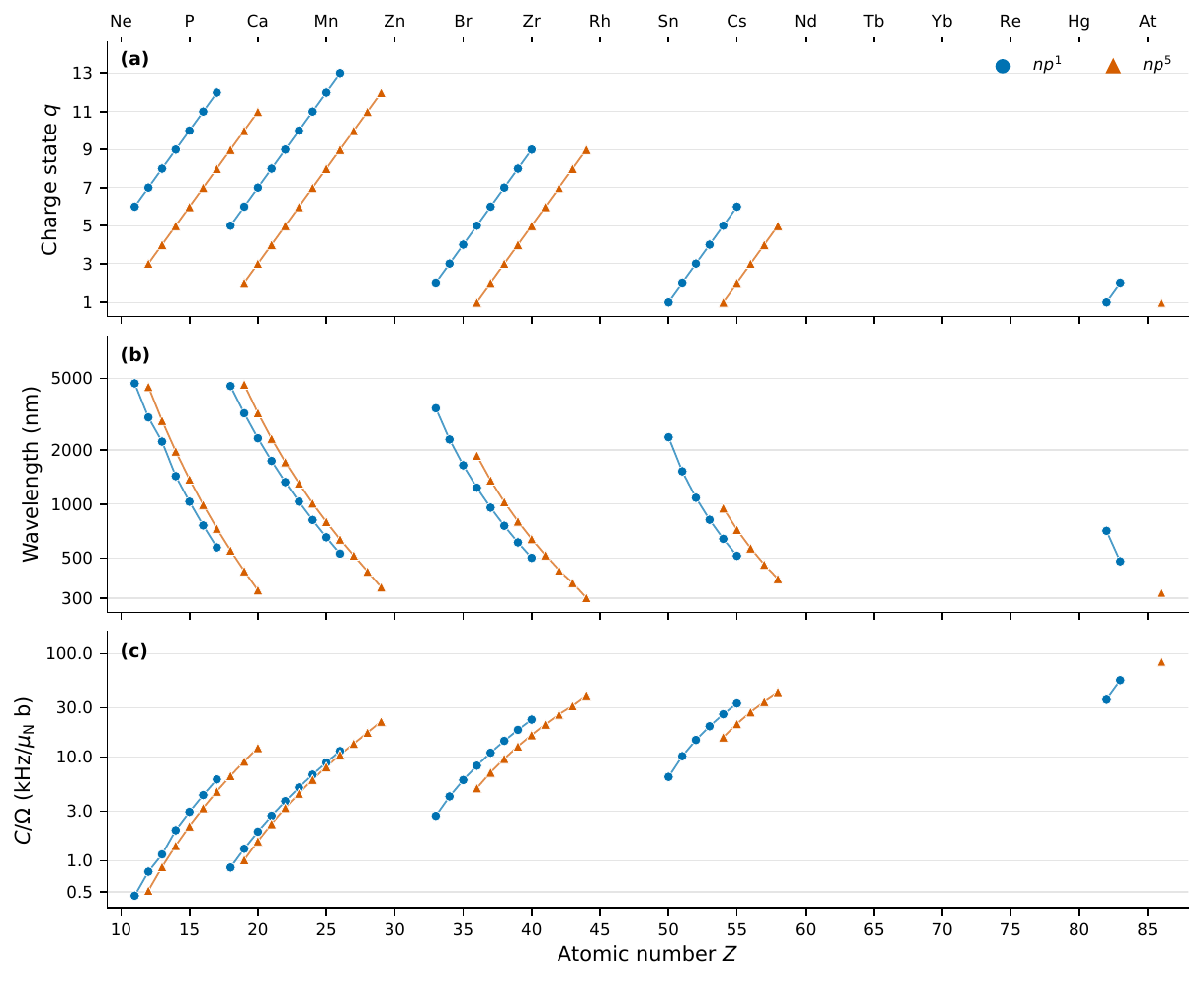}
\caption{Element-resolved synthesis of the 67 candidate ionic doublets in 43 elements. For each candidate, panels (a), (b) and (c) show the charge state $q$, vacuum fine-structure wavelength and adopted octupole electronic factor $C/\Omega$, respectively. Circles denote $np^1$ configurations and triangles $np^5$ configurations; lines connect consecutive members of a given isoelectronic sequence. The wavelength and octupole-factor axes are logarithmic. All candidates satisfying the adopted 300--5000~nm window and, for $np^1$, the 10-ms isolated-doublet M1 lifetime criterion are retained, including multiple charge states of the same element. Octupole factors use the sequence normalizations described in Sec.~\ref{sec:charge_dependence}; these are screened-model estimates, not measured factors. The figure does not impose a nuclear-spin or isotope-availability selection. Exact values and mixing coefficients are tabulated in the Supplemental Material and accompanying numerical data.}
\label{fig:element_candidates}
\end{figure*}

Figure~\ref{fig:element_candidates} presents the selected doublets as a function of atomic number, rather than charge within a sequence. For 22 of the 43 elements, more than one candidate charge state is available within the configurations studied. The choice of configuration can thus have substantial consequences for both optical access and octupole sensitivity. For example, K$^{2+}$, K$^{6+}$ and K$^{10+}$ have fine-structure wavelengths of 4618, 3191 and 426~nm and estimated $C/\Omega$ values of 1.02, 1.31 and 9.09~$\kunit$, respectively. The two $p$-hole options also permit interrogation in the electronic ground state. Across the candidate set, the adopted octupole factors span approximately 0.46--85~$\kunit$. The figure therefore provides a starting point for selecting a system for a given isotope, without assigning a unique optimum charge state: optical access, electronic structure accuracy and the isotope-dependent hyperfine corrections must be considered together. The gaps in atomic number reflect the restricted configurations and screening criteria of this survey.

Our screened relativistic calculations reveal a favourable electronic trend: along the isoelectronic sequences the octupole factor grows with charge, while the M1--E2 correction from the fine-structure partner becomes smaller relative to that factor. The different charge dependence of the hyperfine matrix elements and energy denominator explains this improvement. For In-like ions, including higher radial excitations preserves the trend in both the raw and rescaled calculations. The comparisons with coupled-cluster results for Ga and In and with lower-order correlated factors for ions support the use of the screened model to identify interaction scales and trends. They do not establish the accuracy required to extract nuclear moments. This will require correlated calculations of the octupole and off-diagonal factors and a sufficiently complete treatment of hyperfine mixing for selected ions.

These results suggest that extending the experimental coverage need not rely on developing a different spectroscopy scheme for every element. A common quantum logic architecture can exploit the same fine-structure and hyperfine structure across several sequences, while increasing charge may improve the electronic sensitivity relative to a major higher-order correction. Extending this approach to more complex configurations could broaden the nuclear reach further, but the additional mixing channels and optical-control requirements must be assessed explicitly. The present results provide a basis for choosing systems for dedicated atomic calculations and experimental investigation.

\clearpage
\begin{acknowledgments}
This work was supported by the Research Foundation--Flanders (FWO) through Odysseus Project No.~G0F7321N and International Research Infrastructure Grant No.~I001323N, and by KU Leuven through C1 Grant No.~C14/22/104.
The authors used ChatGPT (OpenAI) to assist with literature searches, manuscript drafting and revision, the development and implementation of numerical calculations, data analysis, and figure generation. The authors take full responsibility for the scientific content of this work.
\end{acknowledgments}

\section*{Data and code availability}

The ancillary files accompanying this article contain the numerical results underlying the figures, the calculated electronic hyperfine factors and second-order mixing coefficients, and the codes and inputs used in the calculations. A README describes the contents of the data tables, including the definitions, units and conventions used. Further details of the calculations and the candidate ions are given in the Supplemental Material.

\bibliography{}
\end{document}

\title{Supplementary Material: Magnetic-octupole hyperfine structure along isoelectronic sequences: prospects for quantum logic spectroscopy}
\author{Ruben de Groote$^{1}$ and Deviprasath Palani$^{2,3}$\\[3pt]
\small $^{1}$Department of Physics and Astronomy, KU Leuven, B-3001 Leuven, Belgium\\
\small $^{2}$National Institute of Standards and Technology, Boulder, Colorado 80305, USA\\
\small $^{3}$University of Colorado, Denver, Colorado 80204, USA}
\date{3 December 2026}
\maketitle

\section{Survey scope and evidence}

The quantitative survey considers single-$p$-electron and single-$p$-hole doublets. The selection criteria and atomic-data qualifications below apply to the same candidate set as the main article.

The simple-$p$ survey uses ground configurations $np^1/np^5$, $n=2$--6, ionic $q\geq1$, vacuum 300--5000 nm, and a 10-ms isolated-doublet M1 screening lifetime for the excited $p^1$ spectroscopy component. The $p^5$ spectroscopy component is ground; the auxiliary $J=1/2$ lifetime receives no identical veto. Approximate rates are $9\times10^9/\lambda_{\rm nm}^3$ and $1.8\times10^{10}/\lambda_{\rm nm}^3$ s$^{-1}$ respectively. For an isolated ground-term doublet, these inverse M1 rates approximate the upper-level radiative lifetimes; the allowed E2 decay gives a small additional contribution. The 164-entry ordinary-chain grid yields 67 candidates with level assignments and fine-structure separations from published atomic data. For four ions the input fine-structure separations are from published atomic calculations: Al$^{8+}$, Cr$^{11+}$, Mn$^{12+}$, Tc$^{8+}$. The I-like sequence ends at Ce$^{5+}$ because the ground configuration of the next ion is disputed \cite{Carvajal2023}. Nd$^{7+}$ and further configuration-crossing/re-entrant/$7p$ cases remain unresolved, not excluded by analogy.

The Tl-like sequence illustrates a limit set by atomic-data coverage. Pb$^+$ and Bi$^{2+}$ are retained with adopted fine-structure intervals of 14081.074 and 20788.18 cm$^{-1}$, corresponding to 710.17 and 481.04 nm. The 164-entry ordinary-sequence grid leaves Po$^{3+}$ and higher Tl-like entries unresolved. The full survey also includes published calculated intervals for Po$^{3+}$ and At$^{4+}$ \cite{VongLevels2026}; these entries are included in the 318-doublet curves but do not satisfy the selected experimental window. These extensions do not change the 67-candidate set. Beyond At$^{4+}$, the adopted Tl-like curve ends at the verified numerical-source coverage rather than at an established configuration change.

Nuclear availability is recorded independently. Of the 43 elements in the 67-candidate set, 31 have naturally occurring $I\geq3/2$ isotopes (44 nuclides in the selected census). The isotope-spin census uses IAEA LiveChart ground-state data \cite{IAEALiveChart}, checked on 30 November 2026. The compiled 78-nuclide table includes long-lived radioactivity and is not an exhaustive radioactive-isotope inventory. Missing $\mu$ or $Q$ remains blank, and no isotope is assigned a nuclear $\Omega$ merely to rank electronic sensitivity.

\section{Conventions and radial quantities}

For a normalized Dirac orbital, \(\int_0^\infty(P^2+Q^2)\,dr=1\). The modern angular quantum numbers are \(\kappa=+1\) for \(p_{1/2}\) and \(-2\) for \(p_{3/2}\). Define \(\mathcal I_k=\int PQr^{-k}\,dr\), with numerical atomic-unit radial functions and radii. The dimensionless screened correction is
\begin{equation}
 S=\frac{3}{2Z^2}\frac{\mathcal I_4}{\mathcal I_2}.
\end{equation}
If dimensional radii are used instead, the right-hand side includes an additional \(a_0^2\). Setting \(S=1\) corresponds to the nonrelativistic zero-binding Coulomb-core limit, not an arbitrary finite-binding hydrogenic orbital \cite{Schwartz1955,Schwartz1957}.

For compactness in the derivations of this supplement only, define \(K_{1,J}=A_J/g_I\), \(g_I=\mu/(I\muN)\), and \(K_3=C/\Omega\). Numerical values of \(K_1\) are in MHz and \(K_3\) in \(\kunit\). The \(p_{3/2}\) magnetic angular factors give
\begin{equation}
 \frac{[K_3]_{\kunit}}{[K^{(v)}_{1,3/2}]_{\mathrm{MHz}}}
 =\frac{10^3\,\mathrm b}{7a_0^2}Z^2S
 =5.10152118705\times10^{-6}Z^2S.
 \label{eq:conversion_supp}
\end{equation}
At fixed configuration and \(J\), the particle/hole convention is applied consistently in the integral transfer. Nuclear-spin normalization is never inferred from raw \(A/\mu\) ratios for different \(I\).

\subsection{Absolute factors and particle--hole conventions}
\label{sec:absolute_factors_supp}

The uncalibrated chains require an absolute amplitude as well as the radial ratio. With the spinor phase convention of Sec.~\ref{sec:radial_solver_supp}, the magnetic-dipole angular reduction gives
\begin{equation}
 [K^{\rm cf}_{1,J}]_{\rm MHz}
 =D\,\frac{4\kappa}{\alpha J(J+1)}\,\mathcal I_2(\kappa),
 \quad
 D=\frac{\mu_0}{4\pi}\frac{\mu_B\mu_N}{h a_0^3}\,10^{-6}.
 \label{eq:absolute_K1_supp}
\end{equation}
In \(D\), constants are in SI units; radial integrals are numerical atomic-unit quantities. For \(p_{3/2}\) the angular coefficient is \(-32/(15\alpha)\), while for \(p_{1/2}\) it is \(16/(3\alpha)\). Their ratio gives the \(-5/2\) entering \(\rho\). The uncalibrated \(K_3\) follows by inserting \(K^{\rm cf}_{1,3/2}\) into Eq.~(\ref{eq:conversion_supp}); there is no experimental amplitude normalization in those entries. The superscript cf distinguishes this central-field value from the dipole-doublet estimate and from a rank-3-reference-normalized factor.

For an ideal single hole in an otherwise closed subshell, the filled-shell tensor sum vanishes. Removing the electron with projection \(-M\) gives
\begin{equation}
 \langle jM|T^{(k)}_0|jM\rangle_{\rm hole}
 =(-1)^{k+1}\langle jM|T^{(k)}_0|jM\rangle_{\rm particle}.
\end{equation}
The diagonal magnetic ranks 1 and 3 therefore retain the same angular sign. No additional hole-sign reversal is inserted in their ratio or absolute factors. This angular statement does not equate the screened particle and hole radial functions, which are calculated separately. The nuclear moments and stretched-state convention remain those of the main article \cite{Schwartz1955,Schwartz1957}.

The core-spin ansatz can also be checked explicitly. Within an \(L=1\), \(S=1/2\) term, projection of \(\mathbf S\) onto \(\mathbf J\) gives
\begin{equation}
 \frac{J(J+1)+S(S+1)-L(L+1)}{2J(J+1)}
 =\begin{cases}-1/3,&J=1/2,\\+1/3,&J=3/2.\end{cases}
\end{equation}
These coefficients explain the cancellation used below. Cancellation is exact within this chosen effective-operator ansatz; the assumption that it captures the dominant core response is a physical approximation.

\section{Shared-potential model and energy fitting}

Both fine-structure orbitals use the normalized point-nucleus central potential
\begin{equation}
 V(r)=-\frac1r\left[q+1+\frac{Z-q-1}{1+2\beta r+\eta\beta^2r^2}\right].
 \label{eq:potential_supp}
\end{equation}
The primary $\eta=1$ denominator is $(1+\beta r)^2$, the Tietz form. Shape probes fix $\eta=0.5,2$ and refit $\beta$ to the same adopted fine-structure interval. The inner charge is $Z$ and the tail charge $q+1$. This is a one-electron Dirac model, not Dirac--Fock or MCDHF; the inner cutoff is numerical and does not model the nucleus \cite{Schwartz1957}.

The positive orbital gap is fitted to the source-labelled fine structure, with the hole's many-electron ordering reversed as specified below. Binding energies from these candidate fits are model predictions, not additional energy constraints. Neutral benchmark comparisons separately test binding-energy fits and simultaneous binding/fine-structure fits.

\subsection{Radial equations, state selection and boundary conditions}
\label{sec:radial_solver_supp}

The implementation solves a one-electron Dirac eigenproblem, not a Dirac--Fock or MCDHF problem. Write the spinor as
\begin{equation}
 \psi_{\kappa m}(\mathbf r)=\frac{1}{r}
 \begin{pmatrix}P(r)\mathcal Y_{\kappa m}(\widehat{\mathbf r})\\
 iQ(r)\mathcal Y_{-\kappa m}(\widehat{\mathbf r})\end{pmatrix},
 \qquad \int(P^2+Q^2)\,dr=1.
\end{equation}
Here \(P,Q\) are real, \(c=1/\alpha\), and \(E<0\) is measured in Hartree relative to the electron rest energy. In atomic units the equations actually integrated are
\begin{align}
 \frac{dP}{dr}&=-\frac{\kappa}{r}P+
       \left[2c+\frac{E-V}{c}\right]Q,\\
 \frac{dQ}{dr}&=\frac{\kappa}{r}Q-\frac{E-V}{c}P.
\end{align}
Both doublet components use the same fitted potential. The positive orbital splitting \(E_{p_{3/2}}-E_{p_{1/2}}\) is matched to the adopted fine-structure interval. For a hole the ordering of the many-electron levels is reversed relative to the removed electron's orbital energy; the same positive orbital splitting therefore represents the \(p^5\), \(J=1/2\) excitation above its \(J=3/2\) ground level.

The independent coordinate is \(x=\ln r\). An additional equation, \(dN/dx=r(P^2+Q^2)\), imposes \(N(r_{\min})=0\), \(N(r_{\max})=1\), with the eigenvalue treated as an unknown parameter. At the inner boundary the regular point-Coulomb solution gives
\begin{equation}
 \frac{Q}{P}=\frac{\gamma+\kappa}{\alpha Z},\qquad
 \gamma=\sqrt{\kappa^2-(\alpha Z)^2}.
\end{equation}
At the outer boundary the decaying Coulomb tail for \(z_\infty=q+1\) is imposed through
\begin{align}
 \lambda&=\sqrt{-E(2+E/c^2)},\qquad
 s=\frac{z_\infty(1+E/c^2)}{\lambda},\\
 \left.\frac QP\right|_{r_{\max}}&=
 \frac{-\lambda+(s+\kappa)/r_{\max}}
      {2c+(E+z_\infty/r_{\max})/c}.
\end{align}
This is the asymptotic boundary condition used by the code; its finite-radius adequacy is checked below. The arbitrary overall phase of an orbital does not affect \(PQ\).

The production domain is \(10^{-7}\leq r/a_0\leq35\). SciPy's \texttt{solve\_bvp} starts with 1600 uniformly spaced log-radius points, relative residual tolerance \(2\times10^{-8}\), and at most 30\,000 adaptive mesh points. A nonrelativistic radial Schr\"odinger solution in the same potential supplies only the initial guess: a tridiagonal finite-difference problem with spacing \(0.0015a_0\) selects the \(n-2\)th p-state radial branch, counting from zero. The small component is initialized from the first Dirac equation. Final large-component node counts must be \(n-2\); the numerical count excludes amplitudes below \(10^{-6}\max|P|\) to avoid counting tail noise.

The converged solution is sampled on 24\,001 log-radius points. Composite Simpson integration evaluates the normalization and
\begin{equation}
 \mathcal I_k=\frac{\int P Q\,r^{1-k}\,dx}
                    {\int(P^2+Q^2)r\,dx}.
\end{equation}
The denominator removes the small residual numerical normalization error. The inner cutoff is a numerical boundary, not a model of nuclear charge or magnetization.

\subsection{Root fitting and acceptance}

A converged fine-structure solution in the same isoelectronic chain supplies an initial screening parameter: $\beta_{\rm seed}=\beta_{\rm ref}(Z/Z_{\rm ref})^{0.85}$. This seed is divided by $\sqrt\eta$ for each fixed shape. The initial bracket is 0.70--1.45 times the resulting centre. A failed sign bracket is expanded by factors 0.6 or 1.65, at most eight times. Brent's method solves
\begin{equation}
 [E_{p_{3/2}}(\beta)-E_{p_{1/2}}(\beta)]-\Delta_{\rm FS}=0
\end{equation}

The energy-fit set comprises 67 candidates and Ga, In, Cl and Br neutral references, each at three shapes, giving 213 fitted potentials. There are 71 distinct candidate/reference species at each shape. The 27 Al-like diagonal-constrained cases modify the operators at these fitted potentials. Source central energy values are fitted without propagated input-energy errors.

\subsection{Energy-constraint variants for the neutral benchmarks}

For the binding-energy comparison, $\eta=1$ and $\beta$ is fitted to the adopted orbital binding. In $p^1$, the $p_{3/2}$ target is the ground-state ionization energy minus the fine-structure excitation; in $p^5$, the ionization energy is an orbital-binding proxy that neglects relaxation and exchange in the open-$p^4$ ionization product. A nonrelativistic search over $0.05\leq\beta a_0\leq12$ supplies a seed, followed by a Dirac binding fit with an initial 0.85--1.15 seed bracket. Fine-structure-only benchmark fits use the binding solution as a starting point, Brent tolerance $2\times10^{-7}a_0^{-1}$, and expand the bracket to 0.55--1.70 times the seed if required. The binding energy is not constrained in that final fit.

The simultaneous two-energy variant minimizes the relative $p_{3/2}$-binding and fine-structure residuals over $0.1\leq\beta a_0\leq10$ and $0.05\leq\eta\leq20$. It uses relative finite-difference step $2\times10^{-4}$, at most 60 residual evaluations, and optimizer tolerances $x_{\rm tol}=2\times10^{-6}$, $f_{\rm tol}=10^{-8}$ and $g_{\rm tol}=2\times10^{-7}$. Residual evaluations use BVP tolerance $8\times10^{-8}$; final orbitals use the production tolerance. Accepted benchmark fits require the intended node counts, normalization error below $5\times10^{-6}$, BVP residual below $10^{-6}$ and relative fitted-energy errors below $2\times10^{-5}$.

\section{Dipole-doublet calibration}

Let \(V_1=K^{(v)}_{1,3/2}\) and let \(c_s\) denote a common effective spin-core amplitude. In the adopted approximation,
\begin{equation}
 K_{1,1/2}=\rho V_1-\frac{c_s}{3},\qquad
 K_{1,3/2}=V_1+\frac{c_s}{3},\qquad
 \rho=-\frac52\frac{\mathcal I_2(p_{1/2})}{\mathcal I_2(p_{3/2})}.
\end{equation}
The opposite spin-projection coefficients cancel in the sum, yielding
\begin{equation}
 V_1=\frac{K_{1,1/2}+K_{1,3/2}}{1+\rho}.
\end{equation}
This is an elimination of the stated effective spin contribution, not all core polarization. In particular, rank-3 response can remain even if the dipole sum is reproduced. The assumption is motivated by the effective-operator treatment of Schwartz and is tested, rather than exact for real atoms \cite{Schwartz1957}.

The Ga and In calculations use experimental magnetic-dipole hyperfine constants $A$, nuclear moments and spins from the respective source papers. The neutral-Cl hyperfine constants $A$ are from Uehara--Horiai Table 2; the Br constants are from Chichinin Table 2, with nuclear moments from the NIST entries recorded in the ledger \cite{LiTangGa2026,LiTangIn2024,Uehara1987,Chichinin2006}. 

\section{Independent benchmarks and literature comparisons}

\begin{table}[htbp]
\centering
\caption{Dipole-calibrated \(K_3\) and independent electronic-factor references, in \(\kunit\). Potential variants change no nuclear/octupole input.}
\begin{tabular}{lrr}
\toprule
Potential constraint & Ga \(4p_{3/2}\) & In \(5p_{3/2}\)\\
\midrule
Binding energy & 0.6454 & 2.9926\\
Fine structure (primary) & 0.6412 & 2.9905\\
Both energies & 0.5940 & 2.9385\\
Independent CCSD & 0.711(11) & 3.250(97)\\
\bottomrule
\end{tabular}
\end{table}

The primary relative enhancement is 4.6642 versus the CCSD ratio 4.5710. The binding and two-energy ratios are 4.6366 and 4.9469. Matching both energies does not improve agreement. These comparisons do not validate charge enhancement because Ga\(\rightarrow\)In also changes principal shell \cite{LiTangGa2026,LiTangIn2024}.

For Cl\(^{35}\), binding, fine-structure and two-energy fits give 0.3660, 0.3698 and 0.3825; for Br\(^{79}\) they give 3.3177, 3.3398 and 3.4861. The primary Cl\(^{37}\) result is 0.3698. Schwartz's corrected Cl\(^{35}\) \(C=-6.95(1.2)\) Hz and extracted \(\Omega=-0.0188~\muN\,\mathrm b\) imply 0.3697. The adopted Br\(^{79}\) corrected \(C=388(8)\) Hz and the published extracted \(\Omega=0.116~\muN\,\mathrm b\) imply 3.3448. These values agree with the corresponding electronic analyses \cite{Schwartz1957,BrownKing1966,Chichinin2006}.

The apparent first-order values, +9.30 Hz for Cl\(^{35}\) and 163 Hz for Br\(^{79}\), must not be combined with corrected-\(C\) nuclear moments. Chichinin's adopted chlorine constants, \(-7.2(1.2)\) and \(-5.5(1.2)\) Hz, and the moments extracted in the Schwartz treatment use different correction conventions. No published \(C\) or \(\Omega\) normalizes the dipole-only Cl/Br predictions. The partner-only constrained correction is projected below, including E2--E2; this does not reproduce every aspect of the full many-body analysis.

As a secondary consistency check, the published In \(6p_{3/2}\) factor is 0.419(13). Using the source's calculated magnetic-dipole hyperfine constants $A$ with the unchanged \(5p\)-fitted potentials gives 0.398--0.406. Both inputs originate in the same calculation, and the potentials overpredict the \(6p\) fine structure, so this is weaker evidence than the primary Ga/In comparison \cite{LiTangIn2024}.

\subsection{Worked independent comparison: neutral \texorpdfstring{\(^{69}\mathrm{Ga}\)}{69Ga}}
\label{sec:Ga_worked_supp}

This example separates energy fitting, experimental dipole normalization and subsequent rank-3-reference transfer. The adopted inputs are \(Z=31\), \(q=0\), \(n=4\), \(\Delta_{\rm FS}=826.19\) cm$^{-1}$ and ground-state IP 5.999302 eV. For \(^{69}\)Ga, \(I=3/2\), \(\mu/\mu_N=2.01659\), \(A_{1/2}=1339.1\) MHz and corrected \(A_{3/2}=190.79435\) MHz \cite{LiTangGa2026,NISTASD}. Input uncertainties and source references accompany the numerical dataset.

Fine-structure fitting gives \(\beta=2.45083487\,a_0^{-1}\), \(\eta=1\), and
\begin{align}
 \mathcal I_2(p_{3/2})&=-0.0117857740, &
 \mathcal I_4(p_{3/2})&=-5.65305901,\\
 \mathcal I_2(p_{1/2})&=0.0259970046, &
 S&=0.748674913,\qquad \rho=5.51448818.
\end{align}
The model splitting is 826.189998 cm$^{-1}$. The resulting p$_{3/2}$ binding is 5.54955 eV, whereas IP$-\Delta_{\rm FS}$ is 5.89687 eV: the primary fit does not impose both energies.

The nuclear factor is \(g_I=1.34439333\), and the experimental doublet gives
\begin{equation}
 K^{(v)}_{1,3/2}
 =\frac{(1339.1+190.79435)/1.34439333}{1+5.51448818}
 =174.6847\ {\rm MHz}.
\end{equation}
Equation~(\ref{eq:conversion_supp}) then yields
\begin{equation}
 K_3^{\rm dipole}
 =(5.10152118705\times10^{-6})(31)^2(0.748674913)(174.6847)
 =0.64117\ \kunit.
\end{equation}
This is the estimate compared with the independent CCSD factor 0.711(11), a 9.8\% difference. The uncalibrated central-field amplitude instead gives 0.60330. In the separate reference-normalized Ga-like sequence, 0.711 is then deliberately used as an input reference; that table entry is not the independent prediction 0.64117. The accompanying numerical example records the full-precision radial integrals and each normalization separately.

\section{Reference transfer, diagonal constraints and scaling}

For each shape independently, rank-3 reference transfer is applied after the energy fit:
\begin{equation}
 K_3(i)=K_3(r)\mathcal I_4(i)/\mathcal I_4(r).
\end{equation}
Ga-like and In-like factors use the published neutral coupled-cluster references 0.711(11) and 3.250(97) $\kunit$. Cl-like and Br-like factors use measured magnetic-dipole hyperfine constants $A_{1/2}$ and $A_{3/2}$ of the neutral atoms. B-, F-, Al-, I-, Tl- and At-like factors use uncalibrated central-field amplitudes. In particular, the I-like results do not use an external octupole reference. Reference uncertainties are common normalization errors; transfer uncertainties are additional. Raw diagonal and off-diagonal rank-1/2 tensors are never multiplied by a rank-three reference normalization.

To test the unadjusted model in a second principal shell, all seven retained B-like candidates are compared with the ground-doublet factors in Table~4 of Verdebout \emph{et al.} \cite{Verdebout2014}. Their MCDHF/relativistic configuration-interaction calculations include valence, core--valence and core--core correlation, with Breit and leading QED contributions in the subsequent configuration-interaction calculation. Their $A_J(I/\mu_I)$ convention is $A/g_I$ when the magnetic moment is expressed in nuclear magnetons; $B_J/Q$ is in MHz/b. Table~\ref{tab:b_unadjusted} gives the published factors and the fractional deviations of the primary-shape screened estimates before any hyperfine constraints. No B-like normalization or model parameter is adjusted to these data.

The screened factors are below the correlated values by 9.1--17.1\% ($A_{1/2}/g_I$), 7.9--15.8\% ($A_{3/2}/g_I$) and 5.0--12.7\% ($B/Q$). The deviations decrease along the sequence except for Al$^{8+}$. For that ion the adopted published-theory splitting is 4500~cm$^{-1}$, whereas Verdebout \emph{et al.} obtain 4899.11~cm$^{-1}$. Since the splitting fixes the screened potential, the comparison for this case includes a difference in the energy input as well as in electronic structure. The original survey input is retained in this comparison.

Dutta and Majumder's independent coupled-cluster study of the B-like sequence separates Dirac--Fock values, correlation corrections and Gaunt contributions \cite{DuttaMajumder2012}. Their results show decreasing relative correlation corrections with increasing charge, with the larger correction in the $J=3/2$ component. This motivates a central-field starting point for the survey.

\begin{table}[htbp]\centering\small
\caption{B-like unadjusted screened factors compared with Verdebout \emph{et al.} \cite{Verdebout2014}. Reference factors are in MHz ($A/g_I$) and MHz/b ($B/Q$); deviations are $100(\mathrm{screened}/\mathrm{reference}-1)$ in percent. All seven retained B-like candidates and the primary potential shape are used.}
\label{tab:b_unadjusted}
\begin{tabular}{lrrrrrr}\toprule & \multicolumn{3}{c}{Published factors} & \multicolumn{3}{c}{Screened deviation (\%)} \\ Ion & $A_{1/2}/g_I$ & $A_{3/2}/g_I$ & $B/Q$ & $A_{1/2}/g_I$ & $A_{3/2}/g_I$ & $B/Q$ \\\midrule
\(Na^{6+}\) & 7692 & 1498 & 2659 & -13.71 & -12.21 & -8.54 \\
\(Mg^{7+}\) & 10640 & 2069 & 3684 & -12.63 & -11.14 & -7.70 \\
\(Al^{8+}\) & 14240 & 2766 & 4935 & -17.14 & -15.77 & -12.67 \\
\(Si^{9+}\) & 18590 & 3604 & 6444 & -10.88 & -9.49 & -6.32 \\
\(P^{10+}\) & 23750 & 4596 & 8232 & -10.23 & -8.88 & -5.82 \\
\(S^{11+}\) & 29790 & 5755 & 10320 & -9.61 & -8.34 & -5.34 \\
\(Cl^{12+}\) & 36800 & 7093 & 12740 & -9.10 & -7.88 & -4.98 \\
\bottomrule\end{tabular}\end{table}

Wang \emph{et al.} calculate the Al-like $3s^2 3p\,{}^2P_{1/2,3/2}$ hyperfine electronic factors with the multiconfiguration Dirac--Hartree--Fock method, treating electron correlation and including Breit and QED corrections \cite{WangAl2023}. They define $A_{\rm el}=AI/(\mu/\muN)=A/g_I$. Their 23 calculated ions span Si$^+$--Kr$^{23+}$; nine belong to the candidate set considered here. The MCDHF electronic factors $A_{1/2}/g_I$ and $A_{3/2}/g_I$ fix a valence amplitude plus an effective core-spin term, while $B/Q$ fixes the E2 amplitude with the model off-diagonal/diagonal ratio preserved. The quoted diagonal uncertainties are tabulated.

The unadjusted screened factors are compared directly with the MCDHF factors in Table~\ref{tab:al_unadjusted}. All three diagonal factors are underestimated, with smaller fractional differences at higher charge. The magnetic-dipole $J=3/2$ factor has the largest discrepancy. Using the two MCDHF magnetic-dipole factors to separate the valence and effective core-spin contributions raises $C/\Omega$ by 3.7--5.9\%. Constraining the magnetic and electric operators decreases the M1--E2 second-order coefficient by 8.9--10.4\% and increases the E2--E2 coefficient by 4.8--10.3\%.

\begin{table}[htbp]\centering\small
\caption{Unadjusted screened diagonal electronic factors relative to the MCDHF results of Wang \emph{et al.} \cite{WangAl2023}. Entries are $100(\mathrm{screened}/\mathrm{MCDHF}-1)$ in percent, before applying the hyperfine constraints. The final column gives the resulting change in $C/\Omega$ when the two MCDHF magnetic-dipole factors are used to determine the valence and core-spin contributions. All calculations use the primary potential shape.}
\label{tab:al_unadjusted}
\begin{tabular}{lrrrr}\toprule Ion & $A_{1/2}/g_I$ & $A_{3/2}/g_I$ & $B/Q$ & Change in $C/\Omega$ \\\midrule
\(Ar^{5+}\) & -4.43 & -10.94 & -4.80 & +5.89 \\
\(K^{6+}\) & -4.06 & -10.39 & -4.27 & +5.43 \\
\(Ca^{7+}\) & -3.74 & -9.83 & -3.76 & +5.03 \\
\(Sc^{8+}\) & -3.55 & -9.38 & -3.46 & +4.76 \\
\(Ti^{9+}\) & -3.34 & -8.99 & -3.16 & +4.49 \\
\(V^{10+}\) & -3.14 & -8.57 & -2.87 & +4.23 \\
\(Cr^{11+}\) & -3.05 & -8.31 & -2.72 & +4.10 \\
\(Mn^{12+}\) & -2.91 & -8.00 & -2.53 & +3.90 \\
\(Fe^{13+}\) & -2.76 & -7.71 & -2.33 & +3.71 \\
\bottomrule\end{tabular}\end{table}

\begin{table}[htbp]\centering\small
\caption{Published Al-like diagonal factors \cite{WangAl2023}, with quoted uncertainties in parentheses, and primary-shape dipole-constrained $K_3$ estimates. $A/g_I$ is in MHz, $B/Q$ in MHz/b, and $K_3$ in $\kunit$.}
\begin{tabular}{lrrrr}\toprule Ion & $A_{1/2}/g_I$ & $A_{3/2}/g_I$ & $B_{3/2}/Q$ & $K_3$ \\\midrule
\(Ar^{5+}\) & 4372(44) & 914(9) & 1585(16) & 0.9121 \\
\(K^{6+}\) & 5828(58) & 1212(12) & 2104(21) & 1.3773 \\
\(Ca^{7+}\) & 7553(76) & 1561(16) & 2714(27) & 2.0072 \\
\(Sc^{8+}\) & 9569(96) & 1965(20) & 3425(34) & 2.8392 \\
\(Ti^{9+}\) & 11902(119) & 2430(24) & 4243(42) & 3.9207 \\
\(V^{10+}\) & 14576(146) & 2957(30) & 5175(52) & 5.3015 \\
\(Cr^{11+}\) & 17618(176) & 3553(36) & 6230(62) & 7.0380 \\
\(Mn^{12+}\) & 21055(211) & 4220(42) & 7416(74) & 9.1993 \\
\(Fe^{13+}\) & 24916(249) & 4964(50) & 8740(87) & 11.8589 \\
\bottomrule\end{tabular}\end{table}

\subsection{Sequence members outside the experimental window}
The main-text factor figure uses 318 ionic doublets, comprising 67 candidates and 251 other doublets. The relative-mixing figure shows the 67 candidates to resolve the experimentally relevant charge range. Each additional potential has shape $\eta=1$ and is fitted to its source-labelled fine-structure interval, with the same node, normalization and residual checks as the selected cases. Ga-like and In-like octupole factors use the neutral coupled-cluster normalization; Cl-like and Br-like factors use the neutral dipole normalization. Raw off-diagonal M1 and E2 tensors determine the same-partner second-order coefficients. No additional potential-shape variants are calculated. All inputs, sources, fits and spin-resolved coefficients accompany the data.

The endpoint audit checks both the ground configuration and the numerical doublet separation. A ground-only entry is insufficient to extend a fitted curve. Archived ASD v5.12 level lists were scanned through $Z=118$, preserving compiled energies, isoelectronic fits and calculations as distinct categories. New splittings with unknown additive offsets are excluded; missing charges are not interpolated. Published tables supplement the compilation \cite{ArtemyevB2013,SafronovaAl2001,VolotkaF2019,FanGa2012,VongLevels2026,AggarwalBr2015}. Table~\ref{tab:figure3_extension} records the adopted endpoints. A data endpoint means the end of the verified numerical inputs used here, not an exhaustive claim that no further calculations exist.

Persistence of the ground configuration does not imply an isolated doublet. Pr$^{10+}$ has $4f$ levels below $5p_{3/2}$ \cite{HCIReview2018}. In Ga-like ions an even-parity level falls below $4p_{3/2}$ near $Z=74$, opening an E1 decay channel \cite{FanGa2012}. The plotted $LS$ M1 lifetime is an isolated-doublet estimate rather than a total lifetime. The first-order factors and same-partner mixing curves do not quantify all effects of these intervening configurations.

\begin{table*}[t]
\caption{Adopted endpoints of the extended curves. Data denotes verified numerical-source coverage, not a physical exclusion. Missing charges remain gaps.}\label{tab:figure3_extension}
\centering\small\begin{tabular}{llrp{9.6cm}}
\toprule Sequence & Last ion & $q$ & Reason \\\midrule
B-like & $\mathrm{Fm}^{95+}$ & 95 & Data: QED table ends at $Z=100$. \\
F-like & $\mathrm{U}^{83+}$ & 83 & Data: highest adopted measured doublet is U$^{83+}$. \\
Al-like & $\mathrm{Fm}^{87+}$ & 87 & Data: RMBPT table ends at $Z=100$. \\
Cl-like & $\mathrm{W}^{57+}$ & 57 & Data: highest adopted interval is W$^{57+}$. \\
Ga-like & $\mathrm{Am}^{64+}$ & 64 & Data: MCDF table ends at $Z=95$; further reported RMBPT values were not numerically verified. \\
Br-like & $\mathrm{W}^{39+}$ & 39 & Data: highest adopted interval is W$^{39+}$. \\
In-like & $\mathrm{Pr}^{10+}$ & 10 & Ground configuration changes to $5s^2 4f$ in Nd$^{11+}$. \\
I-like & $\mathrm{Ce}^{5+}$ & 5 & Ground-configuration assignment of the next ion is disputed. \\
Tl-like & $\mathrm{At}^{4+}$ & 4 & Data: At$^{4+}$ is the last adopted interval. \\
At-like & $\mathrm{Rn}^{1+}$ & 1 & Data: Fr$^{2+}$ has no adopted partner excitation. \\
\bottomrule\end{tabular}
\end{table*}

\section{Screened second-order hyperfine shifts}
\label{sec:mixing_supp}

\subsection{Scope, radial tensors and units}

The same-configuration $np_{1/2}$ partner is the sole intermediate state in the fine-structure-partner calculation for the selected $np_{3/2}$ manifold. The electronic triangle rule permits only ranks $k=1,2$ between these levels. The general M1--M3, E2--M3 and M3--M3 products therefore vanish for this intermediate state; the retained rank-three correction consists of M1--E2 and E2--E2. M1--M1 shifts the energies but its projection onto $C$ is zero. Off-diagonal tensors are evaluated at each of the 216 candidate/reference/shape potentials and for the 27 Al-like diagonal-constrained operator cases. The additional In-like radial-excitation check is specified separately below. Other configurations, full core response, nuclear excitations and finite nuclear distributions are outside this model. No nuclear octupole moment or measured off-diagonal matrix element is fitted.

Let \(\kappa_3=-2\), \(\kappa_1=+1\), and use Condon--Shortley phases. The reduced angular tensor \(\mathcal C_{ab}^{(k)}=\langle\kappa_a\|C^{(k)}\|\kappa_b\rangle\) is
\begin{equation}
 \mathcal C_{ab}^{(k)}=(-1)^{j_a+1/2}\sqrt{(2j_a+1)(2j_b+1)}
 \begin{pmatrix}j_a&k&j_b\\1/2&0&-1/2\end{pmatrix}
 \pi(\ell_a+k+\ell_b),
\end{equation}
where \(\pi\) is one for an even argument and zero otherwise. Define
\begin{align}
 R^{(1)}_{31}&=\int(P_3Q_1+Q_3P_1)r^{-2}\,dr,\\
 R^{(2)}_{ab}&=\int(P_aP_b+Q_aQ_b)r^{-3}\,dr.
\end{align}
The cross integrals use Simpson quadrature on 32\,001 equally spaced log-radius points over the same production radial domain. In numerical atomic units the off-diagonal tensors are
\begin{align}
 t_1&=-\mathcal U_1(\kappa_3+\kappa_1)
 \langle-\kappa_3\|C^{(1)}\|\kappa_1\rangle R^{(1)}_{31},\\
 t_2&=-h\mathcal U_2\mathcal C_{31}^{(2)}R^{(2)}_{31}.
 \label{eq:offdiag_supp}
\end{align}
Here \(t_1\) and \(t_2\) are numerical reduced matrix elements with the \(p_{3/2}\) state as bra, in MHz/\(\muN\) and MHz/b, respectively. The electric particle/hole sign is \(h=+1\) for \(p^1\), \(-1\) for \(p^5\); the magnetic sign is unchanged. The electric conversion is \(\mathcal U_2=(E_h/h_{\rm P})(\mathrm b/a_0^2)10^{-6}\), with \(h_{\rm P}\) Planck's constant and \(\mathrm b=10^{-28}\) m\(^2\). The magnetic conversion \(\mathcal U_1=13074.6952650\) is fixed by requiring the diagonal tensor to satisfy
\begin{equation}
 K_{1,3/2}^{\rm cf}=t_{1,33}s_{J1}/J,\qquad
 s_{jk}=\begin{pmatrix}j&k&j\\-j&0&j\end{pmatrix},\quad J=3/2,
\end{equation}
using the independently implemented physical dipole prefactor given above. In this relation \(t_{1,33}\) is formed from Eq.~(\ref{eq:offdiag_supp}) with both indices 3 and \(R^{(1)}_{33}=2\mathcal I_2(p_{3/2})\). The diagonal electric factor is \((B/Q)_{\rm cf}=2s_{J2}t_{2,33}\). An independent physical-constant evaluation of the magnetic conversion agrees to \(1.2\times10^{-11}\) relatively. Rank-3 reference normalization is not applied to either off-diagonal tensor.

The chosen orbital phase makes the two electron tensors positive in the convention adopted here; the published Ga/In pair is negative. A simultaneous phase reversal leaves \(t_1t_2\), \(t_2^2\) and the shifts unchanged. In the conjugate-hole convention the E2 tensor reverses sign and the denominator reverses sign. These signs are applied before projecting onto \(C\).

\subsection{Angular projection and correction sign}

For nuclear spin \(I\geq3/2\), write \(m=\mu/\muN\), \(u=Q/\mathrm b\). For each of the four \(J=3/2\) hyperfine levels,
\begin{align}
 v_1(F)&=(-1)^{I+1/2+F}
 \begin{Bmatrix}J&I&F\\I&1/2&1\end{Bmatrix}\frac{t_1}{s_{I1}},\\
 v_2(F)&=(-1)^{I+1/2+F}
 \begin{Bmatrix}J&I&F\\I&1/2&2\end{Bmatrix}\frac{t_2}{2s_{I2}},\\
 W_F^{(2)}&=\frac{m^2v_1(F)^2+2mu\,v_1(F)v_2(F)+u^2v_2(F)^2}{\Delta}.
 \label{eq:shift_supp}
\end{align}
Amplitudes and $\Delta=[E(np_{3/2})-E(np_{1/2})]/h_{\rm P}$ are in MHz, so $W_F^{(2)}$ is in MHz. The signed denominator is positive for $p^1$ and negative for $p^5$, with 1 cm$^{-1}$=29979.2458 MHz. Each denominator uses the same adopted fine-structure interval as the fit: observed or evaluated where available, and published theory for the four flagged candidates.

The four-by-four design matrix for offset, \(A,B,C\), is formed at \(F=|I-J|,\ldots,I+J\). Its offset column is one; the other columns are
\begin{equation}
 d_k(F)=(-1)^{I+J+F}
 \begin{Bmatrix}J&I&F\\I&J&k\end{Bmatrix}
 \frac{N_k}{s_{Ik}s_{Jk}},\qquad
 (N_1,N_2,N_3)=(IJ,1/4,1).
 \label{eq:projection_supp}
\end{equation}
The normalization implements \(\mu=\langle T^{(n)}_{10}\rangle\), \(Q=2\langle T^{(n)}_{20}\rangle\) and \(\Omega=-\langle T^{(n)}_{30}\rangle\) with the conventional \(C\). Inverting this matrix on each of \(v_1^2/\Delta\), \(2v_1v_2/\Delta\) and \(v_2^2/\Delta\), then multiplying the \(C\) component by \(10^6\), gives \(D_{11},D_{12},D_{22}\) in Hz per numerical nuclear-moment product. Thus
\begin{equation}
 C_{\rm eff}=C_{\rm true}+\delta C,\qquad
 \delta C[\mathrm{Hz}]=D_{12}m u+D_{22}u^2,
 \qquad D_{11}=0.
\end{equation}
The quoted shift is subtracted from the apparent \(C\); a source's correction ``to add'' has the opposite sign. At \(I=3/2\), the \(C\) column for \(F=0,1,2,3\) is \((-35,21,-7,1)\). The M1--M1 zero follows also from tensor rank, beyond this partner-only model \cite{BeloyDerevianko2008}. E2--E2 need not vanish and is included \cite{LiTangIn2024}.

\subsection{Explicit fine-structure-partner correction for general spin}

Taking the electronic reduced matrix elements to be real in the standard atomic-state phase convention, the rank-three part of the fine-structure-partner shift is
\begin{equation}
\begin{aligned}
\delta C={}&\frac{7}{E(np_{3/2})-E(np_{1/2})}
 \begin{pmatrix}I&3&I\\-I&0&I\end{pmatrix}
 \begin{pmatrix}3/2&3&3/2\\-3/2&0&3/2\end{pmatrix}\\
&\times\sum_F(2F+1)(-1)^{I+3/2+F}
 \begin{Bmatrix}3/2&I&F\\I&3/2&3\end{Bmatrix}\\
&\times\Biggl[
\frac{\mu Q}
 {\begin{pmatrix}I&1&I\\-I&0&I\end{pmatrix}
  \begin{pmatrix}I&2&I\\-I&0&I\end{pmatrix}}
 \begin{Bmatrix}3/2&I&F\\I&1/2&1\end{Bmatrix}
 \begin{Bmatrix}3/2&I&F\\I&1/2&2\end{Bmatrix}\\
&\qquad\times
 \langle np_{3/2}\|T_1^{(e)}\|np_{1/2}\rangle
 \langle np_{3/2}\|T_2^{(e)}\|np_{1/2}\rangle\\
&\qquad+\frac{Q^2}{4\begin{pmatrix}I&2&I\\-I&0&I\end{pmatrix}^{\!2}}
 \begin{Bmatrix}3/2&I&F\\I&1/2&2\end{Bmatrix}^{\!2}
 \langle np_{3/2}\|T_2^{(e)}\|np_{1/2}\rangle^2
 \Biggr].
\end{aligned}
\label{eq:partner_general_explicit}
\end{equation}
Here $I\geq3/2$, the sum spans $F=|I-3/2|,\ldots,I+3/2$, and the signed energy separation is positive for $p^1$ and negative for $p^5$. The first term is M1--E2 interference and the second is E2--E2. This expression is algebraically identical to the numerical angular projection above. The compact tensor and amplitude variables used there identify the intermediate values recorded in the calculation files.

\subsection{Variant constrained by diagonal hyperfine constants}

The empirical variant supplements a common valence amplitude with one effective core-spin operator, as in the diagonal-doublet treatment. Let the input \(A_{1/2},A_{3/2},B\) be in MHz and retain the calculated \(\rho\). Define nuclear-weighted magnetic amplitudes
\begin{equation}
 v_\mu=\frac{I(A_{1/2}+A_{3/2})}{1+\rho},\qquad
 c_\mu=3(IA_{3/2}-v_\mu),\qquad
 \widetilde t_1=\frac{v_\mu}{K_{1,3/2}^{\rm cf}}t_1
       +c_\mu\langle p_{3/2}\|\mathbf S\|p_{1/2}\rangle.
\end{equation}
The spin reduced matrix element is \(-2/\sqrt3\) in the stated phase convention. For E2,
\begin{equation}
 \widetilde t_2=B\frac{t_2}{(B/Q)_{\rm cf}}.
\end{equation}
Both weighted tensors are in MHz and replace \(mt_1,ut_2\) in the amplitudes. Consequently the constrained shift uses measured \(B\) directly and does not require a fitted \(Q\). The two diagonal hyperfine constants $A_{1/2}$ and $A_{3/2}$ are reproduced within the valence-plus-spin ansatz, but other off-diagonal core operators remain undetermined. No measured off-diagonal benchmark is fitted. 

\begin{table}[htbp]
\centering\small
\caption{Adopted illustrative nuclear and diagonal inputs. The hyperfine constants \(A_{1/2},A_{3/2}\) and \(B\) are in MHz, \(\mu\) in \(\muN\), and \(Q\) in b. Source references and nuclear inputs accompany the numerical dataset.}
\label{tab:mix_inputs_supp}
\begin{tabular}{lrrrrrr}
\toprule
Isotope & \(I\) & \(\mu\) & \(Q\) & \(A_{1/2}\) & \(A_{3/2}\) & \(B\)\\
\midrule
\(^{35}\)Cl & 3/2 & 0.82187 & \(-0.08112\) & 1037.209 & 205.04687 & 54.872905\\
\(^{37}\)Cl & 3/2 & 0.68412 & \(-0.06393\) & 863.39 & 170.68637 & 43.245245\\
\(^{79}\)Br & 3/2 & 2.1064 & 0.302 & 5332.55 & 884.809774 & \(-384.878\)\\
\(^{69}\)Ga & 3/2 & 2.01659 & 0.171 & 1339.1 & 190.79435 & 62.51949\\
\(^{115}\)In & 9/2 & 5.5408 & 0.758 & 2281.9504 & 242.164893 & 449.545\\
\bottomrule
\end{tabular}
\end{table}

The Cl inputs use the magnetic-dipole hyperfine constants $A$ from Uehara--Horiai and the electric-quadrupole hyperfine constants $B$ from Fuller quoted by Carette--Godefroid, Eqs.~(18)--(19); Br uses Chichinin's magnetic-dipole hyperfine constants $A$ and the King--Jaccarino electric-quadrupole hyperfine constant $B$ \cite{Uehara1987,Chichinin2006,CaretteGodefroid2011,KingBr1954}. Ga uses the preprint's uncorrected $B$; the mixing-corrected value changes this comparison by only 0.006\%. In uses the journal recommendation $Q=0.758$ b \cite{LiTangGa2026,LiTangIn2024}.

\subsection{Matched-scope benchmark and literature checks}

\begin{table}[htbp]
\centering\small
\caption{Magnitudes of the off-diagonal electronic reduced matrix elements for the primary potential and the identified CCSD tables. Units are MHz/\(\muN\) (M1) and MHz/b (E2). Quoted uncertainties are from the CCSD calculations.}
\begin{tabular}{lrrrr}
\toprule
 & Ga M1 & Ga E2 & In M1 & In E2\\
\midrule
Diagonal-constrained & 306.50 & 850.26 & 572.04 & 1471.62\\
CCSD & 273(30) & 842(13) & 507(16) & 1463(44)\\
\bottomrule
\end{tabular}
\end{table}

The Ga matrix elements are taken from Table V of Li and Tang's preprint (version 1), and the In matrix elements from Table V of their preprint (version 3) \cite{LiTangGa2026,LiTangIn2024}. Both sides of the comparison use the same denominator, angular projection, \(\mu\), \(Q\) and fine-structure partner only. The source's full In correction also includes \(6p\) states and different nuclear inputs, and cannot be compared directly. The constrained M1--E2 products exceed the CCSD central values by 13.37\% (Ga) and 13.49\% (In). Their In/Ga ratio is 3.2303, compared with 3.2268 for CCSD (a 0.11\% central difference); the three-potential range is \(-0.29\%\) to \(+0.21\%\). The In M1 offset exceeds its quoted 3.2\% CCSD uncertainty, whereas Ga's quoted M1 uncertainty is much broader.

\begin{table}[htbp]
\centering\small
\caption{Apparent shifts \(\delta C\) in Hz from the primary potential with diagonal constraints. The literature values use the same sign convention here. E2--E2 is included, not absorbed into M1--E2. }
\label{tab:mix_isotopes_supp}
\begin{tabular}{lrrrr}
\toprule
Isotope & M1--E2 & E2--E2 & Total & Literature total\\
\midrule
\(^{35}\)Cl & 19.07 & \(-2.92\) & 16.15 & 16.25\\
\(^{37}\)Cl & 12.51 & \(-1.81\) & 10.70 & 10.76\\
\(^{79}\)Br & \(-186.60\) & \(-37.30\) & \(-223.90\) & \(-225.0\)\\
\(^{69}\)Ga & \(-46.84\) & 4.27 & \(-42.57\) & ---\\
\(^{115}\)In & \(-1605.62\) & 54.71 & \(-1550.91\) & ---\\
\bottomrule
\end{tabular}
\end{table}

Cl and Br agree with the published corrections to about 0.6\% and 0.5\%, respectively \cite{Schwartz1957,BrownKing1966,Chichinin2006}. The Cl/Br comparisons check the implementation of the diagonal constraints. Raw-orbital total shifts for Ga and In are \(-20.3233\) and \(-654.385\) Hz, compared with constrained \(-42.5735\) and \(-1550.909\) Hz and matched-scope CCSD matrix-element values \(-37.1305\) and \(-1360.650\) Hz.

\subsection{Spin coverage, validation and isotope illustrations}

Each potential and operator choice is evaluated for $I=3/2,2,5/2,3,7/2,4,9/2,5,6$. The 213 fitted-potential cases yield 1917 spin-resolved coefficient sets, and the 27 Al-like diagonal-constrained variants yield 243. The spin range includes naturally occurring $^{138}$La ($I=5$) and $^{50}$V ($I=6$). Electronic coefficients and isotope illustrations are tabulated separately.

In the units used for the tabulated coefficients,
\begin{equation}
 \begin{split}
 C_{\rm eff}[\mathrm{Hz}]={}&1000\,[K_3]_{\kunit}[\Omega]_{\muN\mathrm b}\\
 &+D_{12}[\mu]_{\muN}[Q]_{\mathrm b}+D_{22}[Q]_{\mathrm b}^2.
 \end{split}
 \label{eq:current_C}
\end{equation}
The apparent correction is subtracted to infer first-order $C$. An equivalent false moment is $\delta\Omega=\delta C/(1000K_3)$ in $\muN\mathrm b$, without assuming a true nuclear octupole moment. Isotope illustrations use the tabulated nuclear moments only when both $\mu$ and $Q$ are available; missing values are not zero. The diagonal-constrained benchmark examples use the explicit inputs in Table~\ref{tab:mix_inputs_supp}.

Independent uncoupled Clebsch--Gordan sums reproduce the 6j amplitudes within $8.4\times10^{-17}$ absolutely. The $I=3/2$ and $9/2$ published M1--E2/E2--E2 formulas are reproduced \cite{BeloyDerevianko2008,LiTangIn2024}; all listed spins pass the same projection checks. M1--M1 projection onto $C$ is numerical zero. These tests validate algebra and implementation, not the radial physics.

Numerical convergence is tested for 20 distinct endpoint and representative-ion cases by changing the domain to $r_{\min}=10^{-8}a_0$, $r_{\max}=45a_0$, tightening the BVP tolerance to $4\times10^{-9}$ and using 48,001-point quadrature. Production settings are $10^{-7}a_0$, $35a_0$ and $2\times10^{-8}$, respectively. The largest radial-factor/tensor change is $6.78\times10^{-4}$ (0.068\%), at Rn$^+$. Bi$^{2+}$ and Pb$^+$ reach 0.042\% and 0.036\%. These convergence tests quantify numerical stability within the specified point-nucleus model, not errors from omitted many-body or nuclear effects.

\subsection{Additional radial states in the In-like sequence}

For In and Sn$^+$--Cs$^{6+}$, the additional M1--E2 calculation uses the primary screened potential and the same angular projection, with the signed denominator for each intermediate state. Six higher $p$ shells ($n=6$--11) and six $f$ shells ($n=4$--9) are included. Published gaps replace calculated gaps where recorded in the input ledger. The calculation fits the last three shells of each angular channel to reduced matrix elements proportional to $(n-\delta)^{-3/2}$, using the model binding energies to estimate the quantum defect $\delta$. The remaining discrete sum is evaluated through $n=20000$, followed by a Hurwitz-zeta remainder with the limiting denominator. This is a bound-state-tail estimate; it omits the continuum and other electronic configurations.

The neutral-In CC tensors fix separate M1 and E2 scale factors for the fine partner and the $6p_{1/2,3/2}$ channels \cite{LiTangIn2024}. A common phase is aligned through E2 before taking the ratios. The M1 factors for these three channels are 1.72, $-0.69$ and 1.33; the corresponding E2 factors are 1.19, 0.998 and 1.009. The same factors are then held fixed with ionic charge, and the $6p$ factors are also applied to higher $p$ states of the same angular momentum. The $f$ tensors remain unadjusted. This defines the rescaled sensitivity test, without treating the rescaling as a controlled ionic correlation calculation.

For the ionic members Sn$^+$--Cs$^{6+}$, the additional radial-state contribution is 1.17--1.81\% of the fine-partner M1--E2 contribution with raw tensors and 3.51--5.81\% after rescaling. Across this range the combined coefficient relative to $C/\Omega$ decreases by approximately one quarter in both calculations, as stated in the main text. The full-precision channel tensors, adopted gaps, separate six-shell and tail sums, and the two scenarios are provided in \texttt{results/radial\_channels.csv} and \texttt{results/radial\_mixing.csv}. These records use $I=9/2$; nuclear moments are not inserted. A change of spin multiplies a given rank-three M1--E2 channel by its nuclear angular factor, which cancels in the within-sequence normalized comparison.

\section{Complete candidate factors and mixing coefficients}

The ranges and normalization conventions by isoelectronic sequence are summarized in Table~\ref{tab:sequence_summary}. The following table gives the individual candidate factors and mixing coefficients.

\begin{table}[htbp]
\caption{Ionic $p$-electron and $p$-hole candidates, grouped by isoelectronic sequence. The ion counts sum to 67 ion--charge combinations in 43 distinct elements. One element can occur in more than one sequence at different charges. $C/\Omega$ is in $\kunit$. ``Raw'' denotes an uncalibrated central-field estimate; the dipole and CCSD reference normalizations are described in the text.}
\label{tab:sequence_summary}
\centering\begin{tabular}{lrrrr}\toprule
Chain & Ions & Charge range & $C/\Omega$ range & Norm. \\\midrule
B-like & 7 & 6--12 & 0.460--6.084 & raw \\
F-like & 9 & 3--11 & 0.515--12.312 & raw \\
Al-like & 9 & 5--13 & 0.861--11.434 & raw \\
Cl-like & 11 & 2--12 & 1.019--22.110 & dipole \\
Ga-like & 8 & 2--9 & 2.704--23.031 & CCSD \\
Br-like & 9 & 1--9 & 5.018--39.072 & dipole \\
In-like & 6 & 1--6 & 6.431--33.037 & CCSD \\
I-like & 5 & 1--5 & 15.579--42.074 & raw \\
Tl-like & 2 & 1--2 & 35.870--54.516 & raw \\
At-like & 1 & 1 & 84.802 & raw \\
\bottomrule\end{tabular}
\end{table}

\begin{longtable}{llrrrrr}
\caption{The 67 screened candidates. $C/\Omega$ is in $\kunit$ and $D_{12},D_{22}$ have the units of Eq.~(\ref{eq:current_C}). Mixing coefficients use $I=3/2$ and raw tensors. A dagger marks a published theoretical gap (Al$^{8+}$, Cr$^{11+}$, Mn$^{12+}$, Tc$^{8+}$). The complete dataset provides other spins, sources and shape probes.}\label{tab:current_candidates}\\
\toprule Chain & Ion & $\lambda$ (nm) & $C/\Omega$ & $D_{12}$ & $D_{22}$ & $\tau_{\rm LS}$ (s) \\\midrule\endfirsthead
\toprule Chain & Ion & $\lambda$ (nm) & $C/\Omega$ & $D_{12}$ & $D_{22}$ & $\tau_{\rm LS}$ (s) \\\midrule\endhead
\bottomrule\endfoot
B & \(Na^{6+}\) & 4684.72 & 0.4596 & -1.57e+03 & 2.33e+03 & 11.4 \\
B & \(Mg^{7+}\) & 3027.95 & 0.7847 & -1.99e+03 & 2.95e+03 & 3.08 \\
B & \(Al^{8+}\)$^\dagger$ & 2222.22 & 1.1519 & -2.34e+03 & 3.48e+03 & 1.22 \\
B & \(Si^{9+}\) & 1430.49 & 1.9727 & -2.96e+03 & 4.4e+03 & 0.325 \\
B & \(P^{10+}\) & 1030.80 & 2.9545 & -3.53e+03 & 5.24e+03 & 0.122 \\
B & \(S^{11+}\) & 761.17 & 4.2955 & -4.14e+03 & 6.16e+03 & 0.049 \\
B & \(Cl^{12+}\) & 574.31 & 6.0838 & -4.8e+03 & 7.15e+03 & 0.021 \\
F & \(Mg^{3+}\) & 4488.33 & 0.5153 & -1.42e+03 & -2.11e+03 & 5.02 \\
F & \(Al^{4+}\) & 2905.29 & 0.8717 & -1.83e+03 & -2.71e+03 & 1.36 \\
F & \(Si^{5+}\) & 1963.41 & 1.4024 & -2.28e+03 & -3.38e+03 & 0.42 \\
F & \(P^{6+}\) & 1374.50 & 2.1647 & -2.78e+03 & -4.13e+03 & 0.144 \\
F & \(S^{7+}\) & 991.53 & 3.2251 & -3.33e+03 & -4.95e+03 & 0.0542 \\
F & \(Cl^{8+}\) & 732.96 & 4.6675 & -3.93e+03 & -5.86e+03 & 0.0219 \\
F & \(Ar^{9+}\) & 553.48 & 6.5855 & -4.58e+03 & -6.83e+03 & 0.00942 \\
F & \(K^{10+}\) & 425.51 & 9.0943 & -5.29e+03 & -7.9e+03 & 0.00428 \\
F & \(Ca^{11+}\) & 332.59 & 12.3120 & -6.05e+03 & -9.03e+03 & 0.00204 \\
Al & \(Ar^{5+}\) & 4529.52 & 0.8614 & -589 & 878 & 10.3 \\
Al & \(K^{6+}\) & 3190.53 & 1.3064 & -740 & 1.1e+03 & 3.61 \\
Al & \(Ca^{7+}\) & 2321.26 & 1.9111 & -906 & 1.35e+03 & 1.39 \\
Al & \(Sc^{8+}\) & 1735.81 & 2.7103 & -1.09e+03 & 1.63e+03 & 0.581 \\
Al & \(Ti^{9+}\) & 1325.73 & 3.7523 & -1.28e+03 & 1.92e+03 & 0.259 \\
Al & \(V^{10+}\) & 1031.35 & 5.0864 & -1.5e+03 & 2.25e+03 & 0.122 \\
Al & \(Cr^{11+}\)$^\dagger$ & 816.00 & 6.7611 & -1.72e+03 & 2.59e+03 & 0.0604 \\
Al & \(Mn^{12+}\)$^\dagger$ & 654.00 & 8.8537 & -1.97e+03 & 2.97e+03 & 0.0311 \\
Al & \(Fe^{13+}\) & 530.43 & 11.4342 & -2.23e+03 & 3.36e+03 & 0.0166 \\
Cl & \(K^{2+}\) & 4618.08 & 1.0190 & -485 & -725 & 5.47 \\
Cl & \(Ca^{3+}\) & 3206.98 & 1.5525 & -628 & -939 & 1.83 \\
Cl & \(Sc^{4+}\) & 2311.82 & 2.2745 & -787 & -1.18e+03 & 0.686 \\
Cl & \(Ti^{5+}\) & 1712.33 & 3.2378 & -963 & -1.44e+03 & 0.279 \\
Cl & \(V^{6+}\) & 1305.48 & 4.4661 & -1.15e+03 & -1.73e+03 & 0.124 \\
Cl & \(Cr^{7+}\) & 1010.10 & 6.0628 & -1.36e+03 & -2.05e+03 & 0.0573 \\
Cl & \(Mn^{8+}\) & 798.08 & 8.0400 & -1.58e+03 & -2.38e+03 & 0.0282 \\
Cl & \(Fe^{9+}\) & 637.63 & 10.5313 & -1.82e+03 & -2.75e+03 & 0.0144 \\
Cl & \(Co^{10+}\) & 518.67 & 13.5147 & -2.07e+03 & -3.13e+03 & 0.00775 \\
Cl & \(Ni^{11+}\) & 423.26 & 17.2842 & -2.35e+03 & -3.56e+03 & 0.00421 \\
Cl & \(Cu^{12+}\) & 345.43 & 22.1102 & -2.66e+03 & -4.04e+03 & 0.00229 \\
Ga & \(As^{2+}\) & 3401.36 & 2.7040 & -213 & 327 & 4.37 \\
Ga & \(Se^{3+}\) & 2285.19 & 4.1654 & -299 & 459 & 1.33 \\
Ga & \(Br^{4+}\) & 1642.04 & 5.9980 & -392 & 604 & 0.492 \\
Ga & \(Kr^{5+}\) & 1233.35 & 8.2582 & -493 & 761 & 0.208 \\
Ga & \(Rb^{6+}\) & 955.38 & 11.0195 & -602 & 932 & 0.0969 \\
Ga & \(Sr^{7+}\) & 757.69 & 14.3540 & -720 & 1.12e+03 & 0.0483 \\
Ga & \(Y^{8+}\) & 612.67 & 18.3250 & -844 & 1.31e+03 & 0.0256 \\
Ga & \(Zr^{9+}\) & 502.92 & 23.0313 & -977 & 1.53e+03 & 0.0141 \\
Br & \(Kr^{+}\) & 1862.16 & 5.0185 & -315 & -488 & 0.359 \\
Br & \(Rb^{2+}\) & 1356.02 & 7.0999 & -411 & -637 & 0.139 \\
Br & \(Sr^{3+}\) & 1027.97 & 9.6457 & -515 & -801 & 0.0603 \\
Br & \(Y^{4+}\) & 802.56 & 12.7211 & -628 & -979 & 0.0287 \\
Br & \(Zr^{5+}\) & 641.03 & 16.3944 & -748 & -1.17e+03 & 0.0146 \\
Br & \(Nb^{6+}\) & 520.86 & 20.7644 & -878 & -1.38e+03 & 0.00785 \\
Br & \(Mo^{7+}\) & 429.68 & 25.8936 & -1.02e+03 & -1.6e+03 & 0.00441 \\
Br & \(Tc^{8+}\)$^\dagger$ & 365.68 & 31.2126 & -1.14e+03 & -1.81e+03 & 0.00272 \\
Br & \(Ru^{9+}\) & 301.22 & 39.0718 & -1.32e+03 & -2.1e+03 & 0.00152 \\
In & \(Sn^{+}\) & 2352.11 & 6.4306 & -131 & 213 & 1.45 \\
In & \(Sb^{2+}\) & 1520.68 & 10.1992 & -195 & 319 & 0.391 \\
In & \(Te^{3+}\) & 1084.25 & 14.6536 & -264 & 434 & 0.142 \\
In & \(I^{4+}\) & 818.19 & 19.8841 & -339 & 558 & 0.0609 \\
In & \(Xe^{5+}\) & 641.07 & 25.9792 & -418 & 692 & 0.0293 \\
In & \(Cs^{6+}\) & 515.94 & 33.0367 & -502 & 836 & 0.0153 \\
I & \(Xe^{+}\) & 949.04 & 15.5794 & -278 & -462 & 0.0475 \\
I & \(Cs^{2+}\) & 722.16 & 20.9815 & -354 & -591 & 0.0209 \\
I & \(Ba^{3+}\) & 569.82 & 27.2098 & -434 & -730 & 0.0103 \\
I & \(La^{4+}\) & 462.23 & 34.2945 & -519 & -877 & 0.00549 \\
I & \(Ce^{5+}\) & 384.85 & 42.0738 & -605 & -1.03e+03 & 0.00317 \\
Tl & \(Pb^{+}\) & 710.17 & 35.8698 & -188 & 389 & 0.0398 \\
Tl & \(Bi^{2+}\) & 481.04 & 54.5162 & -273 & 571 & 0.0124 \\
At & \(Rn^{+}\) & 323.68 & 84.8022 & -387 & -845 & 0.00188 \\
\end{longtable}
For $p^1$, $\tau_{\rm LS}$ concerns the excited spectroscopy partner. For $p^5$ it concerns the auxiliary $J=1/2$ partner. It is an isolated-doublet M1 screening lifetime, not an assessed total lifetime.

\section{Checks beyond the single-p-electron and single-p-hole configurations}
\label{sec:extension_checks}

\subsection{Angular factors and the d-state contraction limit}
The extension uses the same potential and normalized Dirac radial functions. Write $\mathcal I_4(\kappa)=\int_0^\infty P_\kappa Q_\kappa r^{-4}\,dr$, with $\kappa=+2$ for $d_{3/2}$ and $-3$ for $d_{5/2}$. In the conventions of the main text the factors multiplying the numerical moment $\Omega/(\muN\,\mathrm b)$ are
\begin{align}
 (C/\Omega)_{p_{3/2}}&=-\frac{8}{35}\mathcal N\mathcal I_4(-2),\\
 (C/\Omega)_{d_{3/2}}&=+\frac{8}{35}\mathcal N\mathcal I_4(+2),\\
 (C/\Omega)_{d_{5/2}}&=-\frac{8}{21}\mathcal N\mathcal I_4(-3),\\
 \mathcal N&=\frac{2}{\alpha}\frac{\mu_0}{4\pi}
 \frac{\mu_B\muN}{h a_0^3}\frac{\mathrm b}{a_0^2}.
\end{align}
Here $\mathcal N$ gives frequencies in Hz. The nonrelativistic small component $Q\simeq\alpha(P'+\kappa P/r)/2$ gives, by integration by parts,
\begin{equation}
 \mathcal I_4(\kappa)\simeq\frac{\alpha}{2}(\kappa+2)\langle r^{-5}\rangle.
\end{equation}
The boundary term vanishes for a regular $d$ radial function. Thus $\mathcal I_4(+2)=2\alpha\langle r^{-5}\rangle$ and $\mathcal I_4(-3)=-\alpha\langle r^{-5}\rangle/2$, yielding the main-text ratio $12/5$. Under uniform nonrelativistic contraction $P_\lambda(r)=\sqrt\lambda P(\lambda r)$ the moment scales as $\lambda^5$. This does not prescribe a $(q+1)^5$ law for screened ions. The particle-to-hole factor for a diagonal rank-$k$ stretched matrix element is $(-1)^{k+1}$; rank three therefore retains its sign.

\subsection{Energy fits and d-state results}
All fits exclude hyperfine data. The one-parameter variants set $\eta=1$ and fit either binding or fine structure. Joint fits vary $\beta$ and $\eta$, restricted to $0.1\leq\beta\leq12$ and $0.05\leq\eta\leq20$; both relative energy residuals must be below $2\times10^{-5}$. For $d^1$, removal energy is the ionization threshold minus the $D_{3/2}$ excitation. For $d^9$, the threshold to an open-shell $d^8$ ion is only a binding proxy, since multiplet structure and relaxation prevent identifying a unique one-electron energy. The hole interval is fitted to the positive magnitude of the auxiliary-electron splitting; its physical level ordering is reversed.

\begin{table}[htbp]
\centering
\caption{Fine-structure-fitted valence factors, in $\kunit$. These are the simple-model values, before many-body corrections.}
\begin{tabular}{llrrr}\toprule
Ion & Configuration & $D_{3/2}$ & $D_{5/2}$ & Ratio\\\midrule
Ca$^+$ & $3d^1$ & 0.00493 & 0.00202 & 2.436\\
Sc$^{2+}$ & $3d^1$ & 0.0187 & 0.00767 & 2.440\\
Sr$^+$ & $4d^1$ & 0.0651 & 0.0255 & 2.556\\
Ba$^+$ & $5d^1$ & 0.392 & 0.140 & 2.802\\
Ni$^+$ & $3d^9$ & 0.229 & 0.0921 & 2.491\\
Cu$^{2+}$ & $3d^9$ & 0.331 & 0.133 & 2.494\\
Ag$^{2+}$ & $4d^9$ & 1.72 & 0.641 & 2.682\\
Au$^{2+}$ & $5d^9$ & 12.0 & 3.53 & 3.397\\\bottomrule
\end{tabular}
\end{table}
The Ba$^+$ $D_{3/2}$ binding-only, fine-structure-only and joint fits give 0.423, 0.392 and 0.374 $\kunit$, respectively. For Cu$^{2+}$ they give 0.118, 0.331 and 0.369, showing greater sensitivity to the energy constraint. The Au$^{2+}$ joint fit is rejected within the stated bounds and iteration budget; its inputs include the measured 12694 $\mathrm{cm}^{-1}$ interval and estimated 30.0(1.6)-eV ionization threshold. The full input ledger records the sources and qualifications of every adopted energy.

The Ba numerical benchmark uses the later factors $+0.584(6)$ and $-0.25(1)$ $\kunit$ \cite{Lewty2013}. The earlier calculation uses a different octupole convention \cite{BeloyBa2008}; within its printed convention, the $D_{5/2}$ factor changes from $-0.1514$ at relativistic Hartree--Fock level to $+0.9636$ with random-phase core response, while structure radiation contributes $-0.8472$ after orbital fitting. These cancellations explain the failure of a valence estimate. In neutral Sc, the published Dirac--Fock factors $+0.0191$ and $+0.0078$ become $-0.058$ and $-0.159$ $\kunit$ after correlations \cite{deGrooteSc2022}. Sc has spectator $4s^2$ electrons and is distinct from the Sc$^{2+}$ model entry above.

\subsection{The neutral nsnp triplet test}
Antisymmetrizing the stretched product $|ns_{1/2},1/2;np_{3/2},3/2\rangle$ gives the $^3P_2,M=2$ state. The $s$ diagonal rank-three matrix element vanishes; a one-body operator also cannot change both orbitals in an exchange contribution. Direct angular recoupling therefore gives exactly the single-$p_{3/2}$ stretched matrix element. The effective orbital fits the $^3P_2-{}^3P_0$ interval, equal to the auxiliary $p$ spin-orbit splitting in the pure one-body configuration model, and optionally the removal energy $\mathrm{IP}-E({}^3P_2)$. Using this interval avoids the $^3P_1$--$^1P_1$ mixing, although other configurations and two-electron relativistic terms can modify the triplet pattern.

\begin{table}[htbp]
\centering
\caption{Neutral $nsnp\,{}^3P_2$ electronic factors in $\mathrm{Hz}/(\muN\,\mathrm b)$. Literature entries are electronic factors, not constants computed with a nuclear single-particle moment \cite{BeloyGeneral2008}.}
\begin{tabular}{lrrrr}\toprule
Atom & Binding fit & FS fit & Joint fit & CI+MBPT\\\midrule
Be & 0.778 & 0.175 & rejected & 0.489\\
Mg & 20.6 & 14.3 & 13.3 & 17.1\\
Ca & 98.7 & 72.2 & 64.9 & 70.3\\
Sr & 705 & 559 & 500 & 530\\
Ra & 11600 & 10400 & 9580 & ---\\\bottomrule
\end{tabular}
\end{table}
For Be, the joint-fit boundary $\eta=0.05$ still misses binding by about 23\% and fine structure by 4.6\%; it is not accepted. Its observed triplet interval ratio $(E_2-E_1)/(E_1-E_0)=3.64$ also departs from the pure one-body value 2. For Sr, the published CI-DHF factor is 354, with Brueckner, screening and random-phase contributions of $+103$, $-42$ and $+115$ $\mathrm{Hz}/(\muN\,\mathrm b)$, respectively \cite{BeloyGeneral2008}. The final agreement with a central potential therefore does not imply small correlations.

For the empirical moment examples in the main text, Tables 1 and 2 of Bofos and Mertzimekis tabulate $\Omega/\langle r^2\rangle$ in $\muN$, rather than $\Omega$ itself. Restoring their radius prescription $\langle r^2\rangle=(3/5)(1.35 A^{1/3}\,\mathrm{fm})^2$ gives approximate magnitudes 0.051, 0.14, 0.48 and 0.55 $\muN\,\mathrm b$ for the selected $^{137}$Ba, $^{69}$Ga, $^{115}$In and $^{209}$Bi entries, respectively \cite{BofosMertzimekis2024}. These values provide a scale, without selecting a preferred extraction for each isotope. The source entries and unit conversion are retained in the accompanying \texttt{moment\_scale.csv} table.

The accompanying calculation code and \texttt{configuration\_tests.csv} table provide the energy inputs, fit variants and rejection status. The angular identity agrees with independent recoupling, and tighter-grid changes in the tested factors are below $10^{-5}$ relative. A unit-charge Coulomb calculation gives the $D_{3/2}:D_{5/2}$ ratio 2.40011. This extension evaluates diagonal octupole factors only; second-order hyperfine mixing is not calculated for these configurations.

\subsection{Fourier width and the interrogation-time scale}
For short Ramsey pulses separated by free evolution $T$, the central-fringe full width at half maximum is $1/(2T)$. For a rectangular Rabi $\pi$ pulse of duration $T$, the excitation probability at detuning $\delta\nu$ is
\begin{equation}
 p(\delta\nu)=\frac{1}{1+(2T\delta\nu)^2}
 \sin^2\!\left[\frac{\pi}{2}\sqrt{1+(2T\delta\nu)^2}\right],
\end{equation}
whose FWHM is approximately $0.799/T$. At $T=5$ ms these widths are 100 and 160 Hz, respectively. Assuming a fitted line-centre uncertainty of one twentieth of the width gives $\sigma_\nu=5$--8 Hz. For independently determined intervals of equal precision, the main-text $I=J=3/2$ combination gives
\begin{equation}
 \sigma_C=\frac{\sqrt{5^2+(-4)^2+1^2}}{400}\sigma_\nu
 =0.0162\,\sigma_\nu,
\end{equation}
so $\sigma_C=0.081$--0.13 Hz. The one-twentieth assumption is a practical line-fitting benchmark, not an intrinsic relation between width and uncertainty. It presumes sufficient repetitions of the complete preparation--interrogation--mapping--readout cycle. The required acquisition time depends on contrast, detection efficiency and cycle overhead. Finite Ramsey-pulse durations, dephasing and technical broadening can modify these ideal Fourier widths. The lifetime estimate refers to survival within each cycle: $e^{-T/\tau}=0.607$ for $T=5$ ms and $\tau=10$ ms, before preparation and mapping are included. Uncertainty in atomic factors and hyperfine-mixing corrections is separate from this spectroscopic estimate.

\section{Reproducibility and model limitations}

The accompanying data and code provide the adopted atomic and nuclear inputs, source references, fitted potential parameters, radial integrals, diagonal and off-diagonal tensors, spin-resolved shifts and numerical checks. Minimal plotting scripts regenerate the figures from the accompanying numerical tables; the separate atomic calculation code solves the screened Dirac problem. The calculation scripts implement the energy fits, diagonal constraints and angular projection specified above. Unrounded numerical records allow the tabulated factors and plotted ratios to be reproduced; the package README gives the execution instructions.

The Ga/In off-diagonal benchmarks use the identified source tensors and the same nuclear inputs, fine-structure denominators and intermediate-state scope on both sides. Unassigned intervals remain explicit gaps in the adopted sequence coverage. Precision nuclear-moment extraction additionally requires validated ionic rank-3 and off-diagonal factors, a sufficient intermediate-state sum, finite nuclear charge and magnetization models, and propagated input and theory uncertainties.